\documentclass[11pt,a4paper]{article}
\usepackage{jcappub}

\usepackage{tabularx}
\usepackage{physics}
\usepackage[colorinlistoftodos,color=pink]{todonotes}
\usepackage{dcolumn}
\usepackage{bm}
\usepackage[T1]{fontenc}
\usepackage{graphicx}
\usepackage{amssymb,amsmath}
\usepackage{booktabs}
\usepackage{multirow}
\usepackage[dvipsnames]{xcolor}
\def\linkcolor{cyan!70!black}

\hypersetup{
colorlinks=true
,urlcolor=\linkcolor
,anchorcolor=\linkcolor
,citecolor=\linkcolor
,filecolor=\linkcolor
,linkcolor=\linkcolor
,menucolor=\linkcolor
,linktocpage=true
,pdfproducer=medialab
}
\usepackage{tikz}
\usepackage{mathtools}
\usepackage[capitalise]{cleveref}
\usepackage{cancel}
\usepackage{feynmp}
\usepackage{soul}
\usepackage{comment}
\usepackage{xspace}

\usepackage[normalem]{ulem}

\usepackage{slashed}
\usepackage{epsfig,psfrag,rotating,soul}
\usepackage{rotfloat}
\usepackage[font={small},justification=Justified, singlelinecheck=false,format=plain]{caption}
\usepackage{colortbl}
\usepackage{soul}
\usepackage{xtab}

\newcommand{\fEdd}{\text{f}_\text{Edd}}

\newcommand{\ktr}{\Gamma_\text{tr}}

\newcommand{\Gprod}{\Gamma_\text{prod}}

\newcommand{\fchi}{f_\chi}
\newcommand{\fchibar}{f_{\bar{\chi}}}
\newcommand{\chibar}{\bar{\chi}}
\newcommand{\phiz}{\phi_0}
\newcommand{\phione}{\phi_1}

\newcommand{\dPi}{\,d\Pi}
\newcommand{\Msq}{|{\mathcal{\overline{M}}|}^2}

\newcommand{\Gann}{\Gamma_\text{ann}}

\newcommand{\hotmodel}{\texttt{s20.0-SFHo-MUONS}}
\definecolor{lime}{HTML}{A6CE39}
\DeclareRobustCommand{\orcidicon}{%
    \begin{tikzpicture}
    \draw[lime, fill=lime] (0,0) 
    circle [radius=0.16] 
    node[white] {{\fontfamily{qag}\selectfont \tiny ID}};
    \draw[white, fill=white] (-0.0625,0.095) 
    circle [radius=0.007];
    \end{tikzpicture}
    \hspace{-2mm}
}
\newcommand{\orcid}[1]{\href{https://orcid.org/#1}{\orcidicon}}

\allowdisplaybreaks

\let\OLDthebibliography\thebibliography
\renewcommand\thebibliography[1]{
  \OLDthebibliography{#1}
  \setlength{\parskip}{0pt}
  \setlength{\itemsep}{0pt plus 0.3ex}
}

\usepackage{fontawesome5}
\makeatletter
\newcommand{\github}[1]{%
   \href{#1}{\faGithubSquare}%
}

\makeatletter
\gdef\@fpheader{}
\makeatother

\begin{document}

\begin{flushright}
    IFT-UAM/CSIC-26-192
\end{flushright}


\title{Supernova emission of neutrinophilic dark fermions: self-consistent cooling bounds from free streaming to trapping}

\author[a]{David Cerde\~no,}
\emailAdd{davidg.cerdeno@ift.csic.es}
\affiliation[a]{Instituto de F\' \i sica Te\'orica, IFT-UAM/CSIC, 28049 Madrid, Spain}

\author[a,b]{Marina Cerme\~no,}
\emailAdd{marina.cermeno@upm.es}
\affiliation[b]{Departamento de FAIAN, ETSIN, Universidad Politécnica de Madrid, Av. de la Memoria~4, E-28040, Madrid, Spain}

\author[a,c]{Karen Mac\'ias C\'ardenas}
\emailAdd{karen.macias@csic.es}
\affiliation[c]{Departamento de F\' \i sica Te\'orica, Universidad Aut\'onoma de Madrid, 28049 Madrid, Spain}

\date{\today}

\abstract{We present a general method to compute supernova cooling bounds on particles pair-produced from a thermal background, by solving the stationary Boltzmann equation from free streaming to trapping. We apply it to neutrinophilic dark fermions coupled through a $Z'$ vector mediator. For light mediators, dark fermions escape ballistically at the couplings that set the cooling bounds, so no blackbody approximation can be made, and the bounds are stronger than previous ones by up to an order of magnitude.
For intermediate mediator masses, dark fermions of each energy decouple from their own surface with partners that are out of local equilibrium, and the bounds are weaker than previous ones by up to three orders of magnitude.
For heavy mediators, contact annihilation and isoenergetic scattering dominate, and our bounds agree in order of magnitude with previous ones. In this regime, the full numerical solution shifts the bounds by tens of percent to a factor of a few, mainly due to in-scattering. The numerical implementation is publicly available in the code \href{https://github.com/Karen-Macias/Dark-Cooling}{\faGithub \ \texttt{DarkCooling}}.}
\maketitle
\clearpage

\section{Introduction}

Core-collapse supernovae (CCSNe) constitute unique laboratories to probe physics beyond the Standard Model in the neutrino sector due to their extreme densities and high temperatures. Approximately $10^{58}$ neutrinos are emitted in a single core-collapse event, releasing most of the gravitational binding energy in the collapse. The only SN neutrinos detected so far came from SN~1987A~\cite{Hirata:1987}. Despite significant astrophysical uncertainties, the observed burst duration of about $10\,\mathrm{s}$ and energy spectrum are broadly consistent with Standard Model expectations~\cite{ Spergel:1987ch, Bahcall:1987ua, Bruenn1985ApJS...58..771B, Hirata:1987,Sato:1987rd}. These observations place strong constraints on any new degrees of freedom that can be produced in the proto-neutron star (PNS) core and provide an additional energy-loss channel, capable of significantly shortening the observed neutrino burst~\cite{Choi:1987sd, Frieman:1987as,Kolb:1988pe,Choi:1989hi, Raffelt:1988rx, Berezhiani:1989za,Raffelt:1990yz, Burrows:1990pk,Schramm:1990pf,Loredo:2001rx,Farzan:2002wx,Fayet:2006sa,Heurtier:2016otg,Chang:2018rso,DeRocco:2019jti,Guha:2018mli,Cerdeno:2023kqo,Manzari:2023gkt,Cappiello:2025tws}.

The impact of a new particle species on supernova cooling is, roughly speaking, determined by the interplay between its mean free path and the size of the PNS. When particle production becomes efficient and the mean free path exceeds the PNS radius, the particles can freely escape and carry away energy during the cooling phase. If their luminosity exceeds that of neutrinos, the observed neutrino burst would be substantially shortened. The smallest coupling at which this happens sets the supernova \textit{free-streaming} cooling bound~\cite{Raffelt:1988rx, Raffelt:1990yz}. However, for larger couplings, the mean free path decreases and the particles become progressively trapped inside the PNS, reducing the efficiency of this cooling mechanism. The largest coupling at which the new particle luminosity still exceeds the neutrino luminosity defines the \textit{trapping} cooling bound \cite{Burrows:1990pk}. The excluded region lies between the free-streaming and trapping bounds, which we also refer to as the lower and upper exclusion bounds. A consistent treatment must therefore describe the transition between the free-streaming and trapping regimes. This transition was derived from first principles in Ref.~\cite{Caputo:2022rca} for singly emitted particles, including only emission and absorption by the medium, with no scattering or annihilation.

Two approaches to the trapping regime have been used in the literature. The first one considers that particles in local thermal equilibrium behave like a blackbody up to some decoupling radius from where they start to free-stream. Therefore, it is sufficient to solve for this ``dark-sphere'' radius without solving the full Boltzmann equation~\cite{Burrows:1990pk, Raffelt:1990yz, Fayet:2006sa,DeRocco:2019jti,Manzari:2023gkt}. In a second approach, the Boltzmann Collision Equation (BCE) is solved along a ray using detailed balance and neglecting scattering. Thus, a luminosity equation that interpolates between free streaming and trapping is obtained. This approach is often called the modified luminosity criterion \cite{Chang:2016ntp,Lucente:2020whw,Caputo:2021rux,Carenza:2023old}, and has mostly been applied to processes with a single new particle in the final state, for which there is no need to track two populations. For a thermal source and no scattering, it describes the transition exactly. Recently, the trapping regime for singly emitted particles has been refined in Ref.~\cite{Fiorillo:2025yzf}. The authors note that the flux, and therefore the cooling bounds, must be evaluated at the neutrinosphere, the region where neutrinos decouple from the medium. Additionally, the luminosity should account for particles produced outside the neutrinosphere that flow back inside.

For particles that can only be pair produced, however, a detailed understanding of annihilation and scattering is necessary.  Annihilation depends on the distribution of the partner, which can be out of local thermal equilibrium where the trapping bounds are set, and scattering couples different rays through angular redistribution. So far, scattering has been included only as a pure loss, using the total scattering rate, or as a partial loss, using the transport scattering rate, without accounting for in-scattering~\cite{Chang:2016ntp, Croon:2020lrf, Blinov:2025aha, Cappiello:2026yzb}. 
To test the corrections to local thermal equilibrium and scattering assumptions, we choose as an example a neutrinophilic dark fermion model with a $Z'$ vector mediator. 

To our knowledge, the trapping regime of this model has so far only been treated with a blackbody approach~\cite{Manzari:2023gkt} and with an escape-probability method~\cite{Cappiello:2025tws}, which is an approximation to the modified luminosity criterion. In this regime, two questions remain open for pair-produced particles: whether the new particles are truly in local thermal equilibrium where the bounds are set, and whether the angular redistribution by scattering can be neglected. 

The dark-sphere treatment assumes diffusive transport up to a decoupling layer. We show that particles can be produced in hotter layers and later decouple at colder layers. This makes them escape ballistically with an out-of-equilibrium distribution. For light mediators, the trapping bounds are set in this regime, before the dark fermions reach diffusion, and they are up to an order of magnitude stronger than previous ones. Moreover, we show that, when scattering dominates, isotropic angular redistribution makes the flux at the neutrinosphere larger than when scattering is treated as a loss. Since scattering dominates the trapping for heavy mediators, this changes the shape of the trapping bound for non-relativistic dark fermions with respect to previous ones: it is weaker at lower dark fermion masses, but extends the excluded region to higher masses.

In this work, we present a general method to solve the stationary BCE for new particles pair-produced from a thermal background during the cooling phase of CCSNe. In particular, we choose a time snapshot of $t\sim1$~s post-bounce from the core-collapse simulation of a 20 solar-mass progenitor with SFHo equation of state \cite{Steiner:2012rk} including muons (\hotmodel) \cite{2016NCimR..39....1M,2017PhRvL.119x2702B,2020PhRvL.125e1104B}. Although we focus on production from neutrinos, our transport method only requires the background distributions to be thermal and isotropic, and can therefore be applied to pair production from other species in the medium. We include pair production, annihilation, and isoenergetic scattering, without assuming \textit{a priori} that the new particles are in local thermal equilibrium. Specifically, in the full numerical treatment, we account for the fact that the annihilation partner can be out of local thermal equilibrium where the dark fermions decouple, and we take into consideration the angular redistribution of dark fermions by isoenergetic scattering. The BCE is solved with a Variable Eddington Factor method~\cite{Rampp:2002bq}, which reproduces both the free-streaming and the diffusion limits. The luminosity is thus obtained self-consistently from free streaming to trapping for any value of the coupling, and the cooling bounds follow from comparing it with a reference neutrino luminosity obtained from the simulation.

This article is organised as follows. In Section~\ref{sec:transport}, we present the transport formalism for new particles pair-produced from a thermal background, including the correction factors to local thermal equilibrium for production and annihilation, and the isoenergetic treatment of scattering. In Section~\ref{sec:model}, we introduce the neutrinophilic $Z'$ model and derive the rates that enter the transport equation. Our results are presented in Section~\ref{sec:results}, where we compare the cooling bounds obtained with the full numerical treatment with previous bounds in the literature, for three representative choices of the dark fermion and mediator masses. We present a general discussion of this work and conclude in Section~\ref{sec:conclusions}. 

\section{Transport of pair-produced dark fermions in supernovae}
\label{sec:transport}

In order to compute the luminosity of dark fermions emitted from a thermal background in the cooling phase of CCSNe, we need their phase-space distribution, $\fchi$. Assuming a static, spherically symmetric background, and working to order $v/c$, it obeys the stationary Boltzmann equation~\cite{Mihalas:1984, Bruenn1985ApJS...58..771B, Rampp:2002bq}
\begin{equation}
  \mu_\chi \pdv{\fchi}{r} + \frac{1-\mu_\chi^2}{r}\pdv{\fchi}{\mu_\chi}
    = \frac{E_\chi}{p_\chi} \big[\Gprod\,(1-\fchi) - \Gamma_{\rm ann}\,\fchi + \Gamma_{\rm sc-in}(1 - \fchi) - \Gamma_{\rm sc-out}\fchi \big],
  \label{eq:boltzmann_full_general}
\end{equation}
where $\mu_\chi$ is the cosine of the angle of the tracked particle with respect to the radial direction, $r$, and $E_\chi=\sqrt{p_\chi^2+m_\chi^2}$ is the energy of the particle, in terms of its mass, $m_\chi$, and the magnitude of its momentum, $p_\chi$. The right-hand side of the equation represents the collision operator, where $\Gprod$ is the dark fermion production rate, $\Gamma_{\rm ann}$ is the dark fermion annihilation rate, and $\Gamma_{\rm sc-in}$ and $\Gamma_{\rm sc-out}$ are the dark fermion--neutrino in-scattering and out-scattering rates, which describe the scattering of dark fermions into and out of a given momentum state, respectively. Throughout this work, \textit{production} refers to $\nu\bar\nu\to\chi\bar\chi$, and \textit{annihilation} to the inverse process, $\chi\bar\chi\to\nu\bar\nu$, which removes dark fermions and, together with scattering, is responsible for their trapping. The production and annihilation rates contain the distribution function of the partner $\fchibar$, so in principle, one should solve a system of coupled Boltzmann equations. 

Since pair processes create and destroy $\chi$ and $\chibar$ together, and in the model considered in this work both species experience the same rates (see Sec.~\ref{sec:model}), their distributions coincide, $\fchibar=\fchi$, and a single equation suffices. Since $\fchibar$ is not known \textit{a priori}, we compute the pair rates for a thermal partner and correct them for its actual distribution, $\Gprod\rightarrow\Gprod^*$ and $\Gamma_{\rm ann}\rightarrow\Gamma_{\rm ann}^*$, as derived in Sec.~\ref{sec:pair}. We approximate the scattering rates as isoenergetic \cite{Bruenn1985ApJS...58..771B, 1994ApJ...433..247C, Shibata2011PThPh.125.1255S, Rampp:2002bq} in Sec.~\ref{sec:elastic_scattering}. Considering these approximations, the Boltzmann equation becomes
\begin{equation}
  \mu_\chi \pdv{\fchi}{r} + \frac{1-\mu_\chi^2}{r}\pdv{\fchi}{\mu_\chi}
    = \frac{E_\chi}{p_\chi} \big[\Gprod^*\,(1-\fchi) - \Gamma_{\rm ann}^*\,\fchi + \phiz\,(J - \fchi) + 3\phione H \mu_\chi \big].
  \label{eq:boltzmann_full}
\end{equation}
The first term includes the corrected pair production rate, $\Gprod^*$, the second term the corrected annihilation rate, $\Gamma_{\rm ann}^*$, and the third and fourth terms account for isotropic and anisotropic isoenergetic scattering, respectively. Here $\phi_\ell$ are the Legendre moments of the out-scattering rate, and $J$ and $H$ the angular moments of the distribution, defined below. We dedicate the following subsections to the derivation of each term. 

\subsection{Pair production and annihilation}
\label{sec:pair}

We consider neutrinos to be in thermal equilibrium, which is a good approximation inside the neutrinosphere. Therefore, the background neutrinos follow Fermi-Dirac distributions, which are isotropic and thus depend only on energy. As we mentioned above, the annihilation rate is proportional to the distribution of $\chibar$, which is not known \textit{a priori} since we are solving for the dark fermion population. Thus, in the most general treatment, the collision operator should be calculated every time the population is evolved. 

An iterative computation of the collision rates makes the solution of the BCE very expensive. Usually, in standard CCSNe simulations, approximations are made to use pre-tabulated neutrino rates from libraries like \texttt{NuLib} \cite{OConnor:2014sgn}. In order to use pre-tabulated dark fermion production and annihilation rates, we adapt the methods of Ref.~\cite{Betranhandy:2025amv} for heavy-lepton neutrino pair processes. The BCE is solved in two modes. In the \textit{reference annihilation} mode we assume the partner $\chibar$ to be in local thermal equilibrium, $\fchibar=\fchibar^{\rm eq}$, so that the source is thermal, and we neglect scattering.  Therefore, in this mode, the distribution function of the partner is known \textit{a priori} and the rates can be pre-tabulated. In the \textit{full} mode, the assumption of local thermal equilibrium for the partner in the annihilation and production rates is corrected by the factors $F$ and $F_{\rm prod}$, respectively, computed from the transported distribution. In addition, scattering is included with its angular redistribution, as described below.

As noted in Ref.~\cite{Betranhandy:2025amv} for neutrino pair processes, assuming a thermal partner can lead to large discrepancies around the neutrinosphere. The same could be true for dark fermions. In the free-streaming limit, the dark fermion population is too small for annihilation to be relevant, so the choice of $\fchibar$ does not affect the solution. In the deep trapping regime, the dark fermions are in local thermal equilibrium, so $\fchibar=\fchibar^{\rm eq}$, and detailed balance holds. Therefore, the choice of $\fchibar$ only affects the solution when dark fermions are out of equilibrium and pair annihilation is relevant. This happens in the transition between trapping and free streaming, where dark fermions decouple. 

To correct the annihilation rate in the transition region, we adapt the method of Ref.~\cite{Betranhandy:2025amv}, developed for neutrino pair processes, in which the annihilation rate computed with a thermal partner is multiplied by a factor $F$ that accounts for its actual distribution. In their formulation, $F$ is a single factor at each radius, independent of the energy of the annihilating neutrino, given by the ratio between the energy density of the partner neutrino obtained from the transport and its value in local thermal equilibrium, 
\begin{equation}
    F = \min\!\left(1,\ \frac{\sum_i \bar E_i\,\Delta\epsilon_i}
{\sum_i \bar J_{i,\rm eq}\,\Delta\epsilon_i}\right),
    \label{eq:F_energy_independent}
\end{equation}
where $\bar E_i$ is the spectral energy density of the partner neutrino in energy bin $i$, of width $\Delta\epsilon_i$, as obtained from the transport, and $\bar J_{i,\rm eq}$ is its value in local thermal equilibrium. Both are zeroth angular moments of the partner distribution, weighted by energy and density of states, and coincide for a static background in equilibrium. In spherical symmetry, the angular moments are defined as integrals of the distribution function over the cosine of the angle with respect to the radial direction, $\mu$, 
\begin{equation}
\begin{aligned}
  J(r,E) &= \tfrac{1}{2}\int_{-1}^{1} f\,d\mu
            &&\text{(0th moment: mean intensity)}, \\
  H(r,E) &= \tfrac{1}{2}\int_{-1}^{1} \mu\, f\,d\mu
            &&\text{(1st moment: flux)}, \\
  K(r,E) &= \tfrac{1}{2}\int_{-1}^{1} \mu^2 f\,d\mu
            &&\text{(2nd moment: pressure)}.
    \label{eq:moments}
\end{aligned}
\end{equation}

The minimum in \cref{eq:F_energy_independent} restricts the correction to a reduction of the annihilation rate with respect to its equilibrium value. Here we apply the same idea to $\chi\bar\chi$ annihilation, with $\chibar$ as the partner, to test the impact of out-of-equilibrium dark fermions on the cooling bounds. The correction factor of \cref{eq:F_energy_independent} is exact when the annihilation rate scales with the energy density of the partner population, but not when it depends non-monotonically on the partner energy, as for resonant annihilation. We therefore generalize $F$ to any $s$-channel annihilation and make it depend on the energy $E_\chi$ of the annihilating dark fermion. We define the corrected annihilation rate as $\Gamma_{\rm ann}^*\equiv F\,\Gamma_{\rm ann}^{\rm eq}$, where $\Gamma_{\rm ann}^{\rm eq}$ is the annihilation rate in \cref{eq:kann0} evaluated at $\fchibar^{\rm eq}$. Using $\fchi = \fchibar$ for a symmetric process, $F$ can be written as
\begin{equation}
  F(r,E_\chi) = \frac{\displaystyle\int_{m_\chi}^\infty w(E_\chi,E_{\chibar})\,J(r,E_{\chibar})\,d E_{\chibar}}
                    {\displaystyle\int_{m_\chi}^\infty w(E_\chi,E_{\chibar})\,\fchibar^{\rm eq}(r,E_{\chibar})\,d E_{\chibar}}, 
  \label{eq:F_factor}
\end{equation}
with $w$ the energy weight given by the annihilation process
\begin{equation}
w(E_\chi,E_{\chibar})=p_{\chibar}\int_{-1}^{1}\!d\cos\theta_{\chi\chibar} \langle\Msq\rangle\ ,
  \label{eq:F_weight}
\end{equation}
where $\langle\Msq\rangle$ is the squared amplitude integrated over the directions of the final-state neutrinos at fixed $s$, $\theta_{\chi\chibar}$ is the angle between the momenta of $\chi$ and $\chibar$, and $J$ is the zeroth angular moment of the dark fermion distribution function. 

In the case of neutrino pair processes, like neutrino pair annihilation into electrons in Ref.~\cite{Betranhandy:2025amv}, Eq.~\eqref{eq:F_factor} reduces to the ratio of energy densities of Eq.~\eqref{eq:F_energy_independent} since $\langle\Msq\rangle\propto G_F^2 s^2$ makes the weight scale like the energy density of the partner. Unlike Ref.~\cite{Betranhandy:2025amv}, we do not bound $F\leq1$ for a general $s$-channel annihilation. For a fixed energy $E_\chi$, the distribution can be locally overpopulated with respect to local thermal equilibrium, especially in the presence of resonant behavior. When the partner is in local thermal equilibrium, $\fchibar=\fchibar^{\rm eq}$ and $F=1$. 

Additionally, in analogy with \cref{eq:F_factor}, we define the factor $F_{\rm prod}$ that corrects $\fchibar$ in the Pauli blocking factor $(1-\fchibar)$ of the production rate, \cref{eq:Gprod0}. Using detailed balance for thermal neutrinos with $\mu_\nu+\mu_{\bar\nu}=0$, $F_{\rm prod}$ can be written in terms of the weight $w$ of Eq.~\eqref{eq:F_weight} as
\begin{equation}
  F_\mathrm{prod}(r,E_\chi) = \frac{\displaystyle\int_{m_\chi}^\infty w(E_\chi,E_{\chibar})\,e^{-E_{\chibar}/T}\,J(r,E_{\chibar})\,d E_{\chibar}}{\displaystyle\int_{m_\chi}^\infty w(E_\chi,E_{\chibar})\,e^{-E_{\chibar}/T}\,\fchibar^{\rm eq}(r,E_{\chibar})\,d E_{\chibar}}.
  \label{eq:F_production_reduced}
\end{equation}
The corrected production rate is
\begin{equation}
  \Gamma_{\rm prod}^*[f_{\chi}]
  = \big(1-F_{\rm prod}\big)\,\int d\Phi\,f_\nu f_{\bar\nu}
  + F_{\rm prod}\,\Gprod^{\rm eq},
  \label{eq:production_interpolation}
\end{equation}
where $\int d\Phi\,f_\nu f_{\bar\nu}$ is the production rate without Pauli blocking, and $\Gprod^{\rm eq}$ is the production rate in equilibrium, given by \cref{eq:Gprod0} evaluated at $\fchibar^{\rm eq}$. Both $F$ and $F_{\rm prod}$ are averages of the ratio $J/\fchibar^{\rm eq}$ of the partner, but the production factor carries the extra weight $e^{-E_{\chibar}/T}$. Deep in the trapping regime $J=\fchibar^{\rm eq}$, so $F_{\rm prod}=1$ and detailed balance holds. In free streaming $J\ll \fchibar^{\rm eq}$, so $F_{\rm prod}\to0$ and the partner does not block production, as in the standard volume-emission calculation. The factor is not bounded from above: where the partner population exceeds its local thermal value, as for $\bar\chi$ streaming outward from hotter layers, $F_{\rm prod}>1$ and production is blocked more strongly than for a thermal partner. 

In \texttt{DarkCooling}, we iterate $F$ and $F_{\rm prod}$ to convergence, simultaneously with the Eddington factor $\fEdd=K/J$, which closes the hierarchy of angular moments. In the \textit{reference annihilation} mode, the correction factors are fixed to $F=F_{\rm prod}=1$ in the trapping regime, so that the production rate $\Gprod^*=\Gamma^{\rm eq}_{\rm prod}$ and the annihilation rate $\Gamma_{\rm ann}^*=\Gamma_{\rm ann}^{\rm eq}$ take their equilibrium values. We assess the impact of out-of-equilibrium distributions on the trapping cooling bounds by calculating and comparing the dark fermion luminosity in the \textit{full} and \textit{reference annihilation} modes.

\subsection{Elastic scattering}
\label{sec:elastic_scattering}

We model the elastic scattering between dark fermions and neutrinos as isoenergetic, i.e., we neglect the energy exchanged in each collision while keeping its full angular dependence. This is analogous to the standard treatment of neutrino--nucleus scattering in core-collapse simulations, which is modeled as isoenergetic because the large mass of the nucleus suppresses its recoil, in contrast to neutrino--electron scattering, which is energy-exchanging. The isoenergetic approximation is justified when the energy exchanged per collision is small compared to the typical dark fermion energies. Moreover, when scattering is subdominant with respect to the number-changing processes, the energy and angular spectrum of the dark fermions is already set and scattering is negligible. We discuss its validity for the model considered in this work in Sec.~\ref{sec:model}.

Although we do not include energy exchange, we do account for angular redistribution. Depending on the mediator mass, scattering can range from nearly isotropic to extremely forward-peaked. Therefore, we include both isotropic and anisotropic contributions of dark fermion--neutrino scattering. For elastic scattering $\chi_1 + \nu_2 \to \chi_3 + \nu_4$, we write the general scattering collision term, $\mathcal{C}_\text{scat}=\Gamma_{\rm sc-in}(1 - \fchi) - \Gamma_{\rm sc-out}\fchi$ in Eq.~\eqref{eq:boltzmann_full_general}, as
\begin{equation}
    \begin{split}
        \mathcal{C}_\text{scat}(E_3,\mu_3)
      = & \Big[\frac{1}{2E_3}\!\int\! \dPi_1 \fchi(E_1,\mu_1)\mathcal{K}^{\rm in}\Big](1-\fchi(E_3,\mu_3))  \\
      & - \Big[\frac{1}{2E_3}\!\int\! \dPi_1(1-\fchi(E_1,\mu_1))\mathcal{K}^{\rm out} \Big]\fchi(E_3,\mu_3) ,
      \label{eq:scattering_operator}
    \end{split}
\end{equation}
where
\begin{align}
    \mathcal{K}^{\rm in} &= \int\dPi_2\dPi_4(2\pi)^4\delta^{(4)}(p_1+p_2-p_3-p_4) \Msq f_{\nu}(E_{2})(1-f_{\nu}(E_{4}))\ ,\nonumber\\
    \mathcal{K}^{\rm out} &= \int\dPi_2\dPi_4(2\pi)^4\delta^{(4)}(p_1+p_2-p_3-p_4) \Msq f_{\nu}(E_{4})(1-f_{\nu}(E_{2})) \ ,   \label{eq:scattering_kernel}
\end{align}
are the in- and out-scattering kernels, $f_\nu$ is the neutrino distribution, $\mu_1$ and $\mu_3$ are the cosines of the angles of $\chi_1$ and $\chi_3$ with respect to the radial direction, and $\cos{\theta_{13}}$ is the cosine of the relative angle between them. We note that the scattering kernels are invariant under rotations around the radial axis as long as the background neutrinos are isotropic, and they only depend on the scalars $E_1$, $E_3$ and $\cos\theta_{13}$ after integrating over the neutrino background. 

Expanding the kernel in Legendre polynomials of $\cos\theta_{13}$ and imposing the isoenergetic condition $E_1=E_3$ (see Appendix~\ref{app:scattering} for details), the scattering collision term takes the standard form~\cite{Bruenn1985ApJS...58..771B, Shibata2011PThPh.125.1255S, Rampp:2002bq}
\begin{equation}
  \mathcal{C}_\text{scat}^\text{iso}(E_3,\mu_3)=
    \sum_\ell \phi_\ell(E_3)\,f_\ell(E_3)\,P_\ell(\mu_3)-\phiz(E_3)\,\fchi(E_3,\mu_3)\,,
  \label{eq:collapsed_main}
\end{equation}
where $f_\ell$ are the Legendre moments of $\fchi$ in $\mu_3$, and 
$\phi_\ell$ are the Legendre moments of the isoenergetic scattering kernel in 
$\cos\theta_{13}$.
We note that $\phiz$ is the total scattering rate and $\phione$ is the forward-peaking moment, from which the transport rate is defined as $\ktr = \phiz-\phione \propto \langle 1-\cos\theta_{13} \rangle$. Expanding up to $\ell=1$,
\begin{align}
    \mathcal{C}_\text{scat}^\text{iso}(E_3,\mu_3) &= \phiz\,(J - \fchi) + 3\phione H \mu_3,
    \label{eq:scattering_term}
\end{align}
where $f_0 = J$ and $f_1 = 3H$, with the angular moments of $\fchi$ defined in Eq.~\eqref{eq:moments}. The first term, $\phiz\,(J - \fchi)$, represents the isotropic contribution to scattering and accounts for neutrinos scattering dark fermions into the ray, $\phiz J$, and scattering them out of the ray, $-\phiz \fchi$. The second term, $3\phione H\mu$, represents the first anisotropic correction to scattering.

Ultimately, we care about the effect of scattering on the observable at hand, the dark fermion luminosity $L_\chi$. Writing the distribution in its Legendre basis, $\fchi=J+3H\mu_3+\sum_{\ell\geq2}P_\ell(\mu_3)f_\ell$, Eq.~\eqref{eq:scattering_term} becomes
\begin{equation}
    \mathcal{C}_\text{scat}^\text{iso}(E_3,\mu_3) = -3\ktr H \mu_3 - \phiz\sum_{\ell \geq 2}P_\ell(\mu_3)f_\ell(E_3).
    \label{eq:scattering_dipole}
\end{equation}
The physical meaning of the dipole contribution $-3\ktr H \mu_3$ is that the flux is damped by the transport rate $\ktr=\phiz-\phione$. This central result shows that the flux can only be attenuated by the total scattering rate $\phiz$ when collisions are isotropic, i.e., $\phione=0$ and the transport rate coincides with the total scattering rate $\ktr=\phiz$. In contrast, strongly forward-peaked scattering rarely changes the direction of the particles: $\phione \rightarrow \phiz$, the transport rate goes to zero $\ktr \rightarrow 0$, and the flux is undamped. In short, isoenergetic scattering diminishes the dark fermion luminosity only when collisions relax the system towards isotropy, either because the collision itself is isotropic or because forward-peaked collisions are frequent enough to accumulate real angular redistribution leading to isotropy. The truncation of the scattering kernel at $\ell=1$ is accurate only for mildly anisotropic collisions, $\langle\cos\theta_{13}\rangle<1/3$. For more forward-peaked scattering, as expected for the $t$-channel exchange of a light mediator, we use the Delta--M method~\cite{Wiscombe:1977JAtS}, which treats the forward peak of the kernel as unscattered while preserving the transport rate $\ktr$ (see Appendix~\ref{app:scattering}). 

We transform Eq.~\eqref{eq:boltzmann_full} into an ordinary differential equation along a ray, $s$, using the method of characteristics
\begin{equation}
  \frac{d\fchi}{ds} = \frac{E_\chi}{p_\chi} \big[\Gprod^*\,(1-\fchi) - \Gamma_{\rm ann}^*\,\fchi + \phiz\,(J - \fchi) + 3\phione H \mu_\chi \big],
  \label{eq:boltzmann_characteristic_eq}
\end{equation}
with the characteristic equations
\begin{align}
    r(s) &= \sqrt{b^2+s^2} ,\\
    \mu_\chi(s) &= \frac{s}{\sqrt{b^2+s^2}},
\end{align}
where $b$ is the impact parameter, which is constant along the ray and defined by $b=r\sqrt{1-\mu_\chi^2}$. For given angular moments $J$, $H$ and partner factors $F$ and $F_{\rm prod}$, Eq.~\eqref{eq:boltzmann_characteristic_eq} is linear in $\fchi$, and can be written in an explicit emissivity $S(s)$ and extinction $\eta(s)$ form,
\begin{equation}
  \frac{d\fchi}{ds} = \frac{E_\chi}{p_\chi}\,\bigl[S(s) - \eta(s)\,\fchi\bigr],
  \label{eq:ray}
\end{equation}
with
\begin{align}
  S(s) &= \Gprod^* + \phiz J + 3\phione H\mu_\chi, \label{eq:source}\\
  \eta(s) &= \Gprod^* + \Gamma_{\rm ann}^* + \phiz. \label{eq:source-sink}
\end{align}
Here $S$ is the emissivity, including production and in-scattering. Applying the boundary condition $\fchi(-s_\mathrm{max})=0$ (no $\chi$ entering from outside), the exact formal solution of Eq.~\eqref{eq:ray} is
\begin{equation}
  \fchi(s) = \int_{-s_\mathrm{max}}^{s}
    \frac{E_\chi}{p_\chi}\,S(s')\,
    e^{-[\tau(s)-\tau(s')]}\,ds',
  \label{eq:formal}
\end{equation}
where
\begin{equation}
  \tau(s) = \frac{E_\chi}{p_\chi}\int_{-s_\mathrm{max}}^{s} \eta(s'')\,ds''
  \label{eq:optical_depth}
\end{equation}
is the optical depth accumulated from the outer boundary. The luminosity of each species, $\chi$ or $\chibar$, through shell $r_i$ is
\begin{equation}
  L_\chi(r_i) = 4\pi r_i^2\,\frac{g_s}{2\pi^2}\int_0^\infty p_\chi^3\,
  H(r_i,p_\chi)\,dp_\chi,
\end{equation}
where $g_s$ is the dark fermion spin degeneracy, $H$ is the flux defined in \cref{eq:moments}, the factor $p_\chi^3 = p_\chi^2E_\chi\,v_\chi$ accounts for the velocity of 
massive dark fermions, $v_\chi$. Splitting the angular integral into the outgoing ($\mu_\chi>0$, $f_\mathrm{out}$) and incoming ($\mu_\chi<0$, $f_\mathrm{in}$) hemispheres, and changing variables at fixed radius $r_i$ to impact parameter $b=r_i\sqrt{1-\mu_\chi^2}$, so that $\mu_\chi\,d\mu_\chi=-b\,db/r_i^2$, we obtain
\begin{equation}
  L_\chi(r_i) = \frac{g_s}{\pi}\int_0^\infty p_\chi^3\,dp_\chi
    \int_0^{r_i}
    \bigl[f_\mathrm{out}(r_i,b) - f_\mathrm{in}(r_i,b)\bigr]\,b\,db,
  \label{eq:L}
\end{equation}
Equation~\eqref{eq:L} is the luminosity per species, so the total dark fermion luminosity is $2L_\chi$. A ray with $b<r_i$ crosses shell $r_i$ at $s_i^\pm=\pm\sqrt{r_i^2-b^2}$, with $f_\mathrm{in}(r_i,b)=\fchi(s_i^-)$ and $f_\mathrm{out}(r_i,b)=\fchi(s_i^+)$. Integrating Eq.~\eqref{eq:ray} between both crossings gives
\begin{equation}
  f_\mathrm{out}(r_i,b) - f_\mathrm{in}(r_i,b)
  = \int_{s_i^-}^{s_i^+}\frac{E_\chi}{p_\chi}\,S(s')\,
      e^{-[\tau(s_i^+)-\tau(s')]}\,ds'
    - \bigl(1-e^{-\Delta\tau_i}\bigr)\,f_\mathrm{in}(r_i,b),
  \label{eq:fout_minus_fin}
\end{equation}
where $\Delta\tau_i$ is the optical depth between both crossings. 
The first term in Eq.~\eqref{eq:fout_minus_fin} is the emissivity inside $r_i$ (production and in-scattering), attenuated up to the outgoing crossing $s_i^+$. The second term is the fraction of the incoming distribution, accumulated entirely outside $r_i$, that is removed from the ray inside $r_i$, by absorption or by scattering out of the ray. Once
inserted in Eq.~\eqref{eq:L}, and in the absence of scattering
($\phiz=\phione=0$), the first term corresponds to $L_\mathrm{PNS}^{(1)}$ in the notation of Ref.~\cite{Fiorillo:2025yzf} (energy produced inside $r_i$ that leaves through $r_i$), and the second to $L_\mathrm{prog}^{(1)}$ (energy produced outside $r_i$ that flows back inward and is absorbed). With scattering, part of what the second term removes from the ray reappears in the first through the in-scattering source $\phiz J$, so this identification only holds for the absorption part.

At the outer radius, $r_\mathrm{out}$, the boundary condition $f_\mathrm{in}=0$ removes the second term. For $r_\mathrm{out}\to\infty$, this gives the luminosity at infinity. However, the physically meaningful quantity is the net energy flux at the neutrinosphere, where both terms contribute: $L_\chi(R_\mathrm{NS})=L_\mathrm{PNS}^{(1)}-L_\mathrm{prog}^{(1)}$, in agreement with  Ref.~\cite{Fiorillo:2025yzf}. The formal solution Eq.~\eqref{eq:formal} along each ray is exact as long as the source and sink are fixed by the background, as is usually the case for particles that are singly emitted or absorbed, such as axions or dark photons. In our case, dark fermions are emitted in pairs, and scattering with neutrinos couples different rays, so the BCE depends on $\fchi$ and $\fchibar$ through $F$, $F_{\rm prod}$, $J$ and $H$.

Since $F$, $F_{\rm prod}$, $J$ and $H$ are not known \textit{a priori}, $\fchi$ cannot be obtained in a single ray sweep, and we solve for them iteratively with the Variable Eddington Factor (VEF) method~\cite{Rampp:2002bq}. Using the VEF method, we obtain the angular moments $J$ and $H$ of the dark fermion distribution, and close the hierarchy with the Eddington factor $\fEdd=K/J$ computed from the formal solution along the rays. The new moments update the in-scattering source and the correction factors, and the procedure is repeated until convergence of $\fEdd$, $F$ and $F_{\rm prod}$. Furthermore, to isolate the effect of angular redistribution, we also consider in \texttt{DarkCooling} a \textit{reference scattering} mode, in which elastic scattering is added to the reference annihilation mode as a pure loss, i.e., neglecting in-scattering.

Finally, \texttt{DarkCooling} includes a diffusion fallback for the regions where the diffusion approximation holds. The code reproduces diffusion deep inside, where the Eddington factor converges to the isotropic closure, $\fEdd=\frac13$, and departs from it when the dark fermion distribution is out of equilibrium, without any assumption on where that happens. 

\section{Neutrinophilic $Z'$ coupled to dark fermions}
\label{sec:model}

To test our methods, we consider a dark fermion $\chi$ interacting with 
Standard Model neutrinos via a massive vector mediator $Z'$. The 
relevant interaction Lagrangian is
\begin{equation}
    -\mathcal{L}_\mathrm{int} \supset g_\nu Z'_\mu \bar{\nu}\gamma^\mu P_L \nu 
    + g_\chi Z'_\mu \bar{\chi}\gamma^\mu \chi\,,
    \label{eq:lagrangian}
\end{equation}
where $g_\nu$ and $g_\chi$ are the couplings of the mediator to 
neutrinos and dark fermions, respectively. We consider $Z'$ to be purely neutrinophilic, meaning that it does not couple to charged leptons or quarks at leading order. Throughout this work, we take $g_\nu = g_\chi \equiv g$ and assume equal couplings 
to all neutrino flavors. A choice is necessary because, on resonance, the rates depend on each coupling separately through the total width $\Gamma_{Z'}$, and not only on their product $g_\nu g_\chi$.

In this model, dark fermion production and annihilation, $\nu + \bar{\nu} \leftrightarrow \chi + \bar{\chi}$, proceed through the $s$-channel, with the $Z'$ either on or off shell. Elastic scattering between dark fermions and neutrinos, $\chi + \nu \rightarrow \chi + \nu$, proceeds through the $t$-channel. The squared amplitudes, summed over the spins of all particles and averaged over the $g_s=2$ spin states of the tracked $\chi$, are
\begin{align}
\Msq_{\nu\bar\nu\leftrightarrow\chi\bar\chi}  =
2\, g^4\,
\frac{(t-m_\chi^2)^2+(u-m_\chi^2)^2+2m_\chi^2\, s}
{(s-m_{Z'}^2)^2+m_{Z'}^2\Gamma_{Z'}^2}\,,
\label{eq:amp_s}\\[4pt]
\Msq_{\chi\nu\to\chi\nu} =
2\, g^4\,
\frac{(s-m_\chi^2)^2+(u-m_\chi^2)^2+2m_\chi^2\, t}
{(t-m_{Z'}^2)^2}\,.
\label{eq:amp_t}
\end{align}
The total decay width of the mediator $\Gamma_{Z'}$ is 
\begin{equation}
\Gamma_{Z'} = \frac{g^2 m_{Z'}}{24\pi}\left[N_\nu 
+ 2\left(1+\frac{2m_\chi^2}{m_{Z'}^2}\right)
\sqrt{1-\frac{4m_\chi^2}{m_{Z'}^2}}\;\Theta(m_{Z'}-2m_\chi)\right],
\label{eq:width}
\end{equation}
where the first term accounts for the decay into neutrino pairs of $N_\nu=3$ flavors, and the second for the decay into $\chi\chibar$ pairs when kinematically allowed.

\subsection{Pair production and annihilation rates}
\label{sec:pair_annihilation}

For the pair production and annihilation process $\nu(p_1)+\bar\nu(p_2)\leftrightarrow\chi(p_3)+\bar\chi(p_4)$, we fix the polar axis along the momentum of the tracked dark fermion, $\mathbf{p}_3$, and describe the other momenta by their angle with respect to $\mathbf{p}_3$: $c_4\equiv\cos\theta_{34}$ for the partner $\bar\chi$, and $z\equiv\cos\theta_{23}$ for the antineutrino $\bar\nu$. We use the four-momentum delta in Eqs.~\eqref{eq:Gprod0} and~\eqref{eq:kann0} to eliminate the neutrino four-momentum $p_1=p_3+p_4-p_2$, so that energy conservation fixes $E_1=E_3+E_4-E_2$, and the on-shell condition $p_1^2=0$ fixes the relative azimuth between $\mathbf{p}_2$ and $\mathbf{p}_4$. This reduction is exact as long as the background distributions are isotropic. Therefore, the reduction holds for thermal neutrinos as well as for the partner $\bar\chi$, since we assume a thermal source that we correct in transport through the $F$ and $F_{\rm prod}$ factors. With five degrees of freedom accounted for, we reduce the 9-dimensional pair annihilation rate to
\begin{equation}
\begin{split}
\Gamma_{\rm ann}(E_3)=&\frac{1}{8E_3(2\pi)^4}
\int_{m_\chi}^{\infty}\!p_4\,dE_4\int_{-1}^{1}\!dc_4
\int_0^{E_3+E_4}\!dE_2 \\
&\times \int_{z_-}^{z_+} \frac{dz}{\sqrt{a z^2+b z+c}}\;
\Msq\;f_4(1-f_1)(1-f_2)\,,
\label{eq:Gprod_red}
\end{split}
\end{equation}
and the production rate $\Gamma_{\rm prod}$ is obtained by replacing $f_4(1-f_1)(1-f_2) \to f_1f_2(1-f_4)$. Both rates are summed over all the $N_\nu$ neutrino flavors. The factor $1/\sqrt{az^2+bz+c}$ is the Jacobian of the azimuthal integration, and the coefficients $a$, $b$, $c$, which depend only on $(E_2, E_4, c_4)$, are given in Appendix~\ref{app:kinematics}.

For a given energy $E_\chi$ of the tracked dark fermion, the invariant mass is maximal for head-on collisions, $s_{\max}=2m_\chi^2+2E_\chi E_{\bar\chi}+2p_\chi p_{\bar\chi}$. For $m_{Z'}>2m_\chi$, annihilation through an on-shell $Z'$, $s=m_{Z'}^2$, is therefore only possible with partners of energy $E_{\bar\chi}\geq E_{\bar\chi,\min}$, where
\begin{equation}
E_{\bar\chi,\min} = 
\frac{1}{m_\chi^2}\left[\left(\frac{m_{Z'}^2}{2}-m_\chi^2\right)E_\chi 
- \frac{p_\chi \, m_{Z'}}{2}\sqrt{m_{Z'}^2-4m_\chi^2}\,\right]
\;\xrightarrow{\;m_\chi\to0\;}\; \frac{m_{Z'}^2}{4E_\chi}\,.
\label{eq:Emin}
\end{equation}
In equilibrium, the partner distribution is $f_4 \sim (1+\exp(E_{\chibar}/T))^{-1}$. Using \cref{eq:Emin} for light dark fermions, the distribution of $\chibar$ for on-shell $Z'$ scales as $f_4 \sim (1+\exp(m_{Z'}^2/4E_\chi T))^{-1}$. After integration, the leading behaviour of the resonant annihilation rate with $\chi$ energy is $\Gann \propto E_\chi^{-2} (1+\exp(m_{Z'}^2/4E_\chi T))^{-1}$. The rate therefore has a maximum at $E_\chi\simeq m_{Z'}^2/8T$. Below it, the rate increases with energy as $\Gann\propto\exp(-m_{Z'}^2/4E_\chi T)$, since less energetic dark fermions need partners further in the Boltzmann tail to reach the resonance. Above it, the rate decreases, approaching $\Gann\propto E_\chi^{-2}$ for $E_\chi\gtrsim m_{Z'}^2/4T$, where typical thermal partners already reach the resonance. The position of this maximum with respect to the local temperature controls the trapping of dark fermions, and can make the decoupling a non-monotonic function of energy. For sufficiently heavy mediators, off-shell annihilation dominates over the Boltzmann-suppressed resonant contribution, and annihilation enters the contact limit, where all the rates scale as $g^4/m_{Z'}^4$. Where this transition happens depends on the dark fermion mass.

The correction factors $F$ and $F_{\rm prod}$ require the weight 
$w(E_3,E_4)$ of Eqs.~\eqref{eq:F_factor} 
and~\eqref{eq:F_production_reduced}, which for this model is
\begin{equation}
  w(E_3,E_4)\propto p_4\int_{-1}^{1}\!dc_4\;
     \frac{s\,(s+2m_\chi^{2})}{(s-m_{Z'}^{2})^{2}+m_{Z'}^2\Gamma_{Z'}^2}\,,
  \label{eq:weight_def}
\end{equation}
with $s=2m_\chi^2+2E_3E_4-2p_3p_4c_4$. The overall normalization cancels in the ratios of Eqs.~\eqref{eq:F_factor} and~\eqref{eq:F_production_reduced}, and the integral can be performed analytically.
Using $ds = 2p_3p_4\,dc_4$, the integral in Eq.~\eqref{eq:weight_def} runs between $s_\pm = 2m_\chi^2 + 2E_3E_4 \pm 2p_3p_4$, and we obtain
\begin{equation}
\begin{split}
  w(E_3,E_4) \propto & \frac{1}{p_3}\Bigg[\,4p_3p_4
  + \left(m_{Z'}^2+m_\chi^2\right)
    \ln\frac{(s_+ - m_{Z'}^2)^2+(m_{Z'}\Gamma_{Z'})^2}{(s_- - m_{Z'}^2)^2+(m_{Z'}\Gamma_{Z'})^2} \\
  & + \frac{m_{Z'}^2\left(m_{Z'}^2+2m_\chi^2\right)-(m_{Z'}\Gamma_{Z'})^2}{m_{Z'}\Gamma_{Z'}}
    \left(\arctan\frac{s_+ - m_{Z'}^2}{m_{Z'}\Gamma_{Z'}}-\arctan\frac{s_- - m_{Z'}^2}{m_{Z'}\Gamma_{Z'}}\right)\Bigg].
  \label{eq:w_exact}
\end{split}
\end{equation}
For $\Gamma_{Z'}\ll m_{Z'}$, the last term dominates whenever the resonance $s=m_{Z'}^2$ lies within $[s_-,s_+]$, and the weight becomes sharply peaked in energy, reflecting the Breit--Wigner structure of the annihilation amplitude.

\subsection{Elastic scattering rates}
For the elastic scattering rate $\chi(p_1)+\nu(p_2)\rightarrow\chi(p_3)+\nu(p_4)$, we choose the polar axis along $\mathbf{p}_3$ as in the production rate, but we use the four-momentum delta to eliminate the outgoing neutrino four-momentum, $p_4=p_1+p_2-p_3$, instead. The remaining angles are the cosine of the angle between the incoming and outgoing dark fermion, $c_1\equiv\cos\theta_{13}$, and the cosine $z\equiv\cos\theta_{23}$ of the angle between incoming neutrino and outgoing dark fermion. The on-shell condition $p_4^2=0$ fixes the relative azimuth between $\mathbf{p}_2$ and $\mathbf{p}_1$. This choice is convenient because $c_1$ fixes the momentum transfer $t$, the relevant quantity for $t$-channel scattering as in the amplitude Eq.~\eqref{eq:amp_t}. The in-scattering rate is 
\begin{equation}
\Gamma_{\rm sc-in}(E_3)=\frac{1}{8E_3(2\pi)^4}
\int_{m_\chi}^{\infty}\!p_1\,dE_1\int_{-1}^{1}\!dc_1
\int_0^{\infty}\!dE_2\int_{z_-}^{z_+}
\frac{dz}{\sqrt{a' z^2+b' z+c'}}\;
\Msq\;f_1f_2(1-f_4)\,,
\label{eq:Gin_red}
\end{equation}
with $E_4 = E_1+E_2-E_3$, the coefficients $a'$, $b'$, $c'$ in Appendix~\ref{app:kinematics}, and the out-scattering rate is obtained by switching $f_1f_2(1-f_4)\to f_4(1-f_1)(1-f_2)$. Both rates are summed over neutrinos and antineutrinos of all flavors. We obtain the scattering kernel of Eq.~\eqref{eq:scattering_kernel} by computing the integrand of Eq.~\eqref{eq:Gin_red} at fixed $(E_1,c_1)$ in the isoenergetic approximation. The Legendre moments $\mathcal{K}_\ell$ follow from Eqs.~\eqref{eq:Kmoments} and~\eqref{eq:isoenergetic_kernel}. Only the first two moments enter the transport, through the scattering 
rates $\phiz$ and $\phione$ of Eq.~\eqref{eq:phi_ell}, which give the transport rate $\ktr=\phiz-\phione$.

Since scattering proceeds through the $t$-channel, its angular 
distribution depends on the mediator mass. For heavy mediators, $m_{Z'}^2\gg|t|$, the propagator in Eq.~\eqref{eq:amp_t} is nearly constant and the angular dependence is mild, whereas for light mediators small momentum transfers are enhanced and scattering becomes increasingly forward-peaked, which is the case addressed by the Delta--M treatment of Sec.~\ref{sec:transport}. 

Regarding the isoenergetic approximation, for light dark fermions and mediators, pair annihilation dominates and scattering is a subdominant effect. For heavy mediators, scattering dominates over pair annihilation. We estimate that energy exchange only becomes relevant at couplings above the cooling bounds. Another scattering channel allowed for this model is dark self-interactions ($\chi$SI). They are only relevant for light mediators, and are not frequent enough to form a dark fluid at the couplings that set the bounds \cite{Fiorillo:2024upk}. Hence, we neglect both energy exchange in dark fermion--neutrino scattering and $\chi$SI. Nevertheless, $\chi$SI, even if they do not form a fluid, could have interesting indirect effects on the heat transport between neutrinos and the dark sector. We leave a detailed study of their impact for future work.

We extend the transport past the neutrinosphere radius, up to 30~km, so that the feedback of dark fermions produced or scattered outside the neutrinosphere is also included. As a first approximation, we consider neutrinos thermal up to 30~km. This only affects scattering feedback across the neutrinosphere, which is dominant over annihilation for heavy mediator masses. We have checked that including the angular beaming of neutrinos outside the neutrinosphere, with a thermal profile fixed at the neutrinosphere decoupling temperature, gives bounds comparable to those obtained with thermal neutrinos.

\section{Results}
\label{sec:results}
\begin{figure}[!t]
    \centering
    \includegraphics[width=0.8\linewidth]{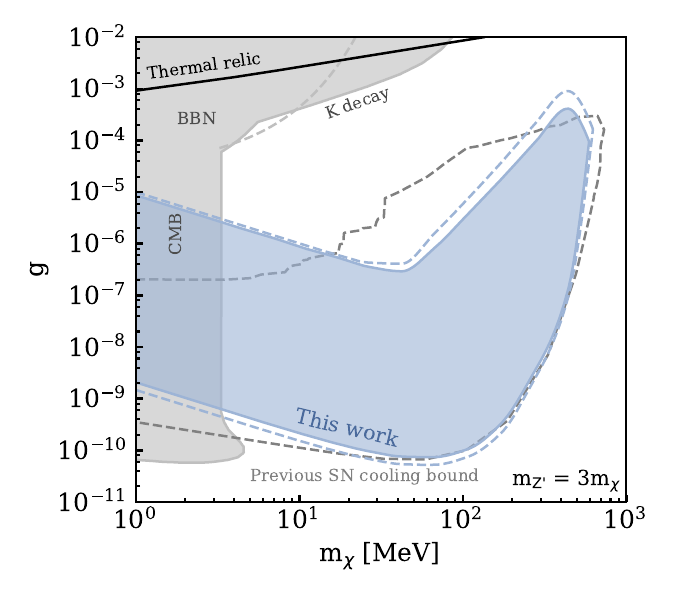}
     \caption{Cooling bounds for the fixed mass ratio $m_{Z'}=3m_\chi$. The solid  blue region is the cooling bound using $L_\mathrm{ref}=9.86\times10^{52}$ erg/s as the neutrino luminosity reference. The dashed blue line uses $L_\mathrm{ref}=5 \times10^{52}$ erg/s consistent with the reference used in previous bounds in the literature (dashed gray line) \cite{Cappiello:2025tws}. We also show constraints from kaon decays \cite{Dev:2024ygx}, BBN \cite{Dev:2025tdv}, and $N_{\rm eff}$ through the CMB \cite{Li:2023puz}. The black line shows the couplings that reproduce the thermal relic abundance~\cite{Cappiello:2025tws}.}
    \label{fig:cooling_bounds_hot_case2}
\end{figure}

We present the main results obtained with the numerical treatment of Sec.~\ref{sec:transport}, implemented in \texttt{DarkCooling}, in the full and reference modes. We consider three cases: a light dark fermion with a mediator mass ranging from light to heavy; a fixed ratio between the dark fermion and mediator masses; and a heavy mediator with varying dark fermion mass. For each case, we show three types of figures. The cooling bounds are shown in the plane of mass and coupling (\cref{fig:cooling_bounds_hot_case1,fig:cooling_bounds_hot_case2,fig:cooling_bounds_hot_case3_compare}). We obtain them by computing the couplings at which the total luminosity, $L_{\rm tot}^\chi=2L_\chi$, crosses a reference neutrino luminosity, which we calculate at the neutrinosphere for the \hotmodel$\,$ model. The blue region is excluded by our full treatment and the dashed gray lines show previous bounds in the literature. 

We also show the approximate decoupling radius as a function of the dark fermion energy for three benchmark masses (\cref{fig:spheres_case1,fig:spheres_case2,fig:spheres_case3}), each at its trapping cooling bound. For each energy, a decoupling sphere is the radius beyond which dark fermions of that energy escape without further interactions of a given type. Beyond the number sphere (solid line), dark fermions are no longer produced or annihilated, so their number at that energy is frozen. Beyond the scattering sphere (dash-dotted line), they no longer scatter with neutrinos, so they stop diffusing and stream freely. The effective sphere (dashed line) defines an effective radius that combines the effects of annihilation and scattering. These radii are computed along radial rays, which is enough to illustrate their energy dependence. 

The background purple shading indicates the kinematic limit, light purple for resonant annihilation and dark purple for contact annihilation. The horizontal dotted line marks the neutrinosphere, obtained by fitting the neutrino luminosity of the core-collapse simulation of choice. In all cases we use the \hotmodel$\,$ profile. For the light dark fermion case we keep the muon neutrino chemical potential, whereas for the other two cases we set it to zero, as in Ref.~\cite{Cappiello:2025tws}, to compare directly with their bounds. 

Finally, we show the dark fermion luminosity $L_\chi$ as a function of the coupling $g$ for the three cases, each at three benchmark masses (\cref{fig:luminosity_vs_coupling_case1,fig:luminosity_vs_coupling_case2,fig:luminosity_vs_coupling_case3}). Each panel shows the full numerical result (solid black), from which the cooling bounds are obtained, and the annihilation (dashed dark blue) and scattering (dash-dotted light blue) reference modes of Sec.~\ref{sec:transport}. The horizontal dashed line indicates the reference neutrino luminosity $L_{\rm ref}$. For each dark fermion mass, the couplings for which $L_\chi\geq L_{\rm ref}$ are excluded. 

We find that the cooling bounds in the trapping regime depend on the combination of the kinematic conditions and the type of emission. If the mediator can be produced on shell, annihilation is resonant and dominates over scattering. In this case, light dark fermions escape either from the hottest layers (\textit{deep emission}) or from energy-dependent decoupling surfaces (\textit{energy-resolved surface emission}), depending on the mediator mass. In the contact limit of annihilation, the mediator is too heavy to be produced on shell. Therefore, scattering dominates, and dark fermions decouple from a nearly energy-independent surface surrounded by a scattering atmosphere, a \textit{dilute blackbody}. 

\subsection{Light dark fermion, $m_\chi=1$~MeV}

We first consider the case where the dark fermion is light. For concreteness, we fix the dark fermion mass to $m_\chi=1$~MeV. The reference neutrino luminosity is $L_{\rm ref}=1.0\times10^{53}\,{\rm erg\,s^{-1}}$ at the neutrinosphere for the \hotmodel$\,$ model. 

We note that a dark fermion of this mass in thermal equilibrium with neutrinos in the early universe, as well as a mediator of a few MeV, would heat the neutrino bath after neutrino decoupling, which is disfavoured by BBN and CMB measurements of $N_{\rm eff}$~\cite{Escudero:2018mvt,Sabti:2019mhn,Escudero:2019gzq,Gola:2026}.  We use this mass as a benchmark to illustrate the transport regimes and to compare with previous bounds in the literature~\cite{Manzari:2023gkt}, since the supernova cooling bounds do not depend on the cosmological history. 

\begin{figure}[!t]
    \centering
    \includegraphics[width=0.8\linewidth]{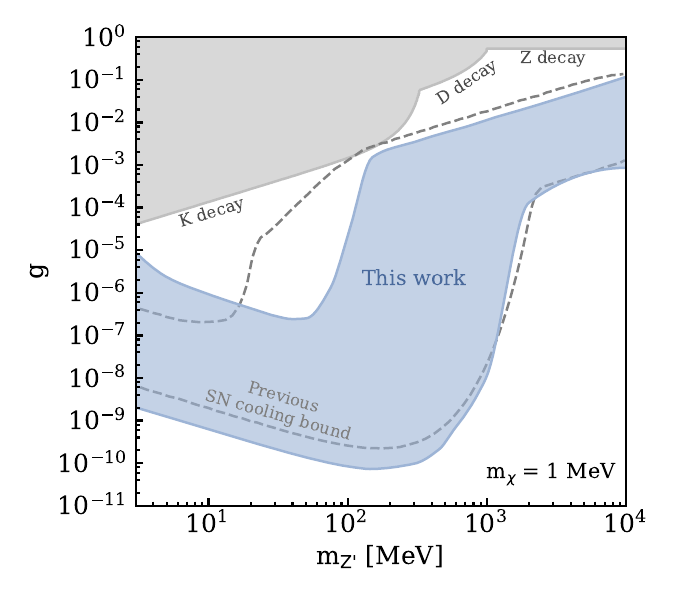}
    \caption{Cooling bounds for the light dark fermion case, mass $m_\chi$ fixed to 1 MeV. The solid blue region is this work's cooling bound using $L_\mathrm{ref}=1\times10^{53}$ erg/s as the neutrino luminosity reference, consistent with the reference used in previous bounds in the literature (dashed gray line \cite{Manzari:2023gkt}). Constraints from kaon, $D$ meson, and $Z$ decays from Refs.~\cite{Dev:2024ygx,Dev:2025tdv}.}
    \label{fig:cooling_bounds_hot_case1}
\end{figure}

We show our bounds (blue region) in \cref{fig:cooling_bounds_hot_case1} against previous cooling bounds (dashed gray line \cite{Manzari:2023gkt}) and constraints from meson and $Z$ decays for comparison \cite{Dev:2024ygx,Dev:2025tdv}. Our dark fermion free-streaming bounds are a factor $\sqrt{5/18}$ below those of Ref.~\cite{Manzari:2023gkt}, which is fully accounted for by two differences. First, our bound considers coupling to the three neutrino flavors, instead of one flavor at a time, which increases the luminosity at fixed coupling by a factor $9/5$. Second, the public code of Ref.~\cite{Manzari:2023gkt} includes an additional factor $1/2$ in the neutrino emissivity. Once both are taken into account, the free-streaming bounds for the dark fermion agree to within a few percent. 
Furthermore, our results take into account an important contribution to the total luminosity that, to our knowledge, has been overlooked in the literature for neutrinophilic models coupled to dark sectors: the total luminosity should account for \textit{all escaping} degrees of freedom. This contribution matters for the free-streaming bounds. When resonant production dominates, the process $\nu \bar{\nu} \rightarrow \chi \chibar$ can be factorized into the production and decay of an on-shell mediator $\nu \bar{\nu} \rightarrow Z' \rightarrow \chi \chibar$. If the mediator decays outside the neutrinosphere, the $Z'$ is the escaping degree of freedom, independently of what it decays into later. In this case, the total luminosity is carried away by the mediator, not by the dark fermions, $L_{\rm tot} = L_{Z'}$. For resonant production in free streaming, $L_{Z'} = L^\chi_{\rm tot}/{\text{BR}}$, where ${\rm BR}$ is the branching ratio of $Z'\to\chi\chibar$, and both luminosities scale as $g^2$. Thus, the coupling of the free-streaming bound is rescaled as $g_\text{corrected} = \sqrt{\text{BR}} \times g_\text{original}$ as long as it decays outside. This correction is already included in our free-streaming bounds in \cref{fig:cooling_bounds_hot_case1}.

In the trapping regime, for mediator masses $m_{Z'}\lesssim50$~MeV, light dark fermions are produced in the hottest layers and escape ballistically through a narrow energy window. For $m_{Z'}\lesssim15$~MeV, our upper exclusion bounds are stronger by up to an order of magnitude compared to previous bounds. As discussed in \cref{sec:pair_annihilation}, the resonant annihilation rate for high-energy light dark fermions, $E_\chi\gtrsim m_{Z'}^2/4T$, scales as $\Gann \propto 1/E_\chi^2$. Therefore, the optical depth also scales as $\tau \propto 1/E_\chi^2$, which makes the probability of escaping rise with energy. However, highly energetic dark fermions are Boltzmann-suppressed. The luminosity is therefore carried by a narrow window of high energies, where the escape probability is not negligible and the Boltzmann suppression is moderate, which favours the hottest layers. We call this combination of kinematic and escape conditions \textit{deep emission}. The dark-sphere treatment of Ref.~\cite{Manzari:2023gkt} instead assumes that all energies decouple in local thermal equilibrium from a single, colder surface, and therefore underestimates the luminosity.

\begin{figure}[!t]
    \centering
    \includegraphics[width=\linewidth]{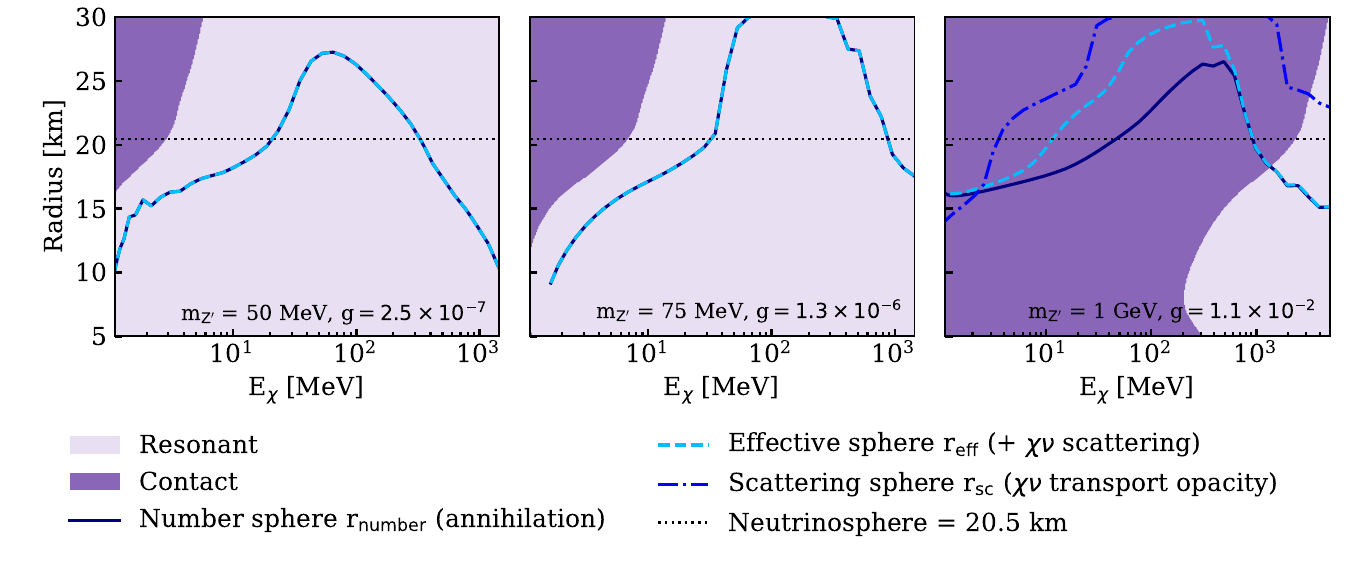}
 \caption{Number sphere (solid line), scattering sphere (dash-dotted line), and effective sphere (dashed line) as a function of energy for three benchmark mediator masses, with the coupling fixed at the trapping bound, and $m_\chi=1$~MeV. The background shading indicates the kinematic limit of annihilation: resonant (light purple) or contact (dark purple). The horizontal dotted line marks the neutrinosphere radius. }
    \label{fig:spheres_case1}
\end{figure}

In the left panel of \cref{fig:spheres_case1}, the decoupling radius increases at low energies. For energies larger than $E_\chi \sim 20$~MeV, dark fermions decouple outside the neutrinosphere. The maximum decoupling radius is at $E_\chi\sim60$~MeV and it decreases again for larger energies. At high energies, dark fermions annihilate resonantly with typical thermal partners, so that only the most energetic ones escape, from the deepest and hottest layers. At low energies, dark fermions can only annihilate resonantly with partners in the tail of the thermal distribution, and they escape from decoupling surfaces at radii that increase with energy. The trapping bound is set at the transition between deep and surface emission for $m_{Z'} \sim 50$~MeV. 

\begin{figure}[!t]
    \centering
    \includegraphics[width=\linewidth]{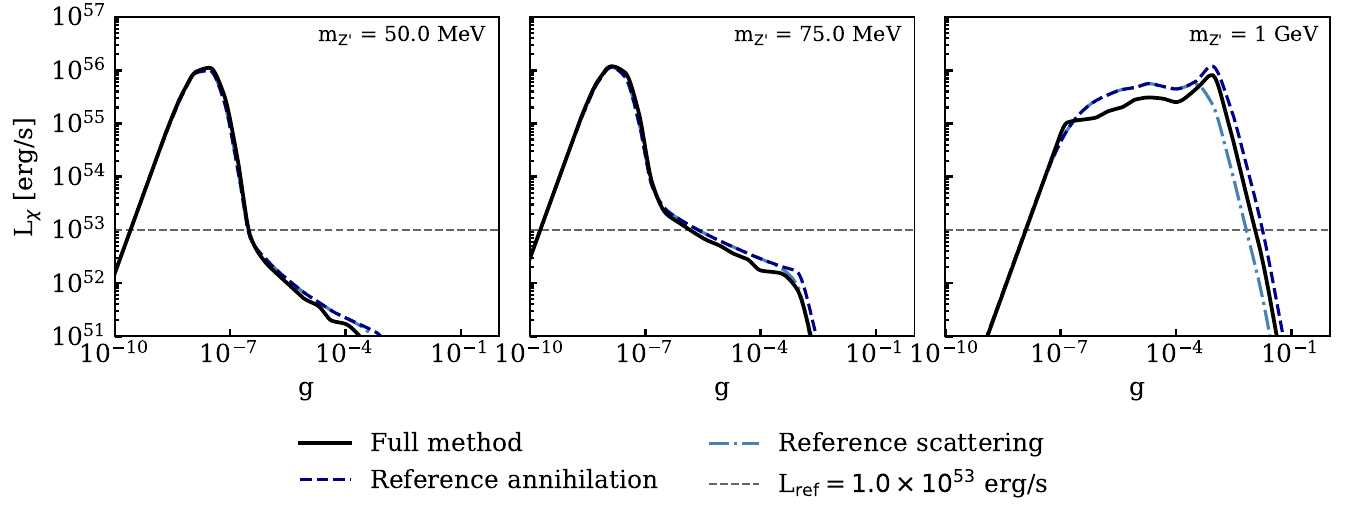}
    \caption{Dark fermion luminosity $L_\chi$ as a function of coupling $g$ for three benchmark mediator masses of the light dark fermion case: $m_{Z'}=50$~MeV, 75~MeV and 1~GeV. Full method (solid black), reference annihilation (dashed dark blue) and reference scattering (dash-dotted light blue) luminosity curves are compared against the reference neutrino luminosity (horizontal dashed grey).}
    \label{fig:luminosity_vs_coupling_case1}
\end{figure}

In the left panel of \cref{fig:luminosity_vs_coupling_case1}, both production and annihilation are resonant and scale as $g^2$. The luminosity rises, reaches a single maximum value, and then drops with increasing coupling. We note that all three curves comparing the full and reference methods agree at the trapping bound, which indicates that annihilation is the dominant trapping process and the partner correction is negligible, so a thermal source for $\chibar$ is adequate. The escaping high-energy dark fermions themselves are not in local thermal equilibrium, since they leave by deep emission. For $m_{Z'}=50$~MeV, the low-energy surface emission is subdominant compared to the high-energy deep emission. In this case, the reference annihilation mode reproduces the full numerical result.

For $50\lesssim m_{Z'}\lesssim150$~MeV, the trapping bounds in Fig.~\ref{fig:cooling_bounds_hot_case1} are weaker than previous ones by a mass-dependent factor, which reaches three orders of magnitude at $m_{Z'}\sim50$~MeV and decreases until both converge in the contact limit. In this range, resonant annihilation is Boltzmann-suppressed, since the energy of the partner $\chibar$ required to reach the resonance, $E_{\chibar} \geq m_{Z'}^2/4E_\chi$, is well above the local temperature. 

Unlike to deep emission, the escape probability drops steeply with energy and only low-energy dark fermions escape, roughly in the range $m_\chi\lesssim E_\chi\lesssim m_{Z'}^2/4T$, which favors colder layers. The emission at each energy comes from where the optical depth to the surface reaches unity, and each energy leaves from its own number sphere at its own temperature. Therefore, the luminosity is a superposition of local blackbodies. We call this \textit{energy-resolved surface emission}.

The dark-sphere prescription of Ref.~\cite{Manzari:2023gkt} instead puts the whole spectrum on one sphere at one temperature, after averaging the mean free path $\lambda$ over energy, which is only a good approximation if $\lambda$ barely depends on energy. In this mass range, $\lambda$ varies with energy by many orders of magnitude for a fixed radius and coupling, and the resulting bound depends on how that average is taken. Averaging $\lambda$ itself lets the soft $\chi$ set the sphere deep and hot, and then gives that blackbody to the resonant $\chi$ as well, even though they really decouple farther out where it is colder. This overestimates $L_\chi$ and pushes the upper exclusion bound too high. Averaging $\lambda^{-1}$ instead puts the sphere where the resonant $\chi$, which carry most of the luminosity, decouple. We checked that their prescription with the correct average roughly follows our energy-resolved result between 50 and 150~MeV.

For $m_{Z'}=75$~MeV (middle panel of \cref{fig:spheres_case1}), the decoupling radius increases with energy over the whole range of energies that contribute to the luminosity, and this regime corresponds to surface emission. As in the left panel, the number and effective spheres coincide, showing that scattering plays no role. Furthermore, production is resonant, whereas annihilation is only resonant with partners $\chibar$ whose energy is well above the local temperature. This makes the opacity exponentially suppressed, but still dominant, with respect to off-shell annihilation. As a result, the luminosity does not decrease as steeply with increasing coupling as in the previous case, leading to a plateau, $L_\chi\propto 1/\ln g^2$, over a broad range of couplings  (middle panel of \cref{fig:luminosity_vs_coupling_case1}). The reference annihilation and scattering curves agree with each other, which means annihilation is dominant, and slightly disagree with the full method. The latter indicates that the partners are not in local thermal equilibrium, and assuming a thermal source ($F=F_{\rm prod}=1$) overestimates the luminosity and shifts the trapping bound by $\sim28\%$. The size of the partner correction is shown in \cref{fig:summary_plot_effects_case1} of Appendix~\ref{app:effects}.

As the mediator mass increases, for $m_{Z'}\gtrsim150$~MeV, it can no longer be produced or annihilated on shell, and off-shell contact annihilation and scattering take over. A dark-sphere treatment is accurate if scattering is approximated as diffusive trapping \cite{Keil:2002in}.
A dark-sphere with a scattering atmosphere is sometimes known in the literature as a \textit{dilute blackbody}. As mentioned before, our full numerical method automatically reduces to diffusion when the dark fermion distributions are in local thermal equilibrium. In the contact annihilation limit, all the rates scale as 
$g^4/m_{Z'}^4$, so a constant factor $k$ in the opacities shifts the trapping bound by a factor $k^{-1/4}$, independently of the treatment of the transport. Moreover, scattering acting as diffusion also shifts the bounds by a constant factor with respect to bounds only including contact annihilation. Accounting for the differences in neutrino flavor and the factor of $2$ mentioned before gives a factor $k=6$. Thus, our upper exclusion bounds in \cref{fig:cooling_bounds_hot_case1} agree with $6^{-1/4}$ times those of Ref.~\cite{Manzari:2023gkt} when only contact annihilation is considered. 

For $m_{Z'}=1$~GeV (right panel of \cref{fig:spheres_case1}), annihilation is in the contact limit, and the scattering sphere lies outside the number sphere, so that the effective decoupling radius is set by both processes. The trapping bound is dominated by isoenergetic elastic scattering. The number sphere is almost energy-independent at low energies, and scattering adds a slight energy dependence to the effective sphere. In this case, the three luminosity curves in the right panel of \cref{fig:luminosity_vs_coupling_case1}, corresponding to the reference and full modes, are distinct. The full luminosity curve lies between the reference annihilation and scattering curves, which indicates that the partners could be out of local thermal equilibrium ($F, F_{\rm prod}\neq1$) or that in-scattering is significant. We tested the effects separately and found that, for this case, the main contribution is from isotropic in-scattering. A breakdown of the effects that shape the trapping bounds is presented as a summary plot in \cref{fig:summary_plot_effects_case1} of Appendix~\ref{app:effects}. 
\subsection{Fixed mass ratio between the dark fermion and mediator, $m_{Z'}=3m_\chi$}

A common and illustrative benchmark is to consider a fixed ratio between the dark fermion and mediator masses. In \cref{fig:cooling_bounds_hot_case2} we present our cooling bounds as the solid blue region assuming $m_{Z'} = 3m_\chi$. We use $L_\mathrm{ref}=9.86\times10^{52}$ erg/s as the neutrino luminosity reference, calculated from \hotmodel$\,$ with vanishing muon neutrino chemical potential. The dashed blue line uses $L_\mathrm{ref}=5 \times10^{52}$~erg/s, the reference luminosity of Ref.~\cite{Cappiello:2025tws}, to compare directly with their bounds (dashed gray line). We also show constraints from kaon decays~\cite{Dev:2024ygx}, BBN~\cite{Cappiello:2025tws}, and the CMB~\cite{Li:2023puz}, as well as the thermal relic abundance line~\cite{Cappiello:2025tws}. As in the light dark fermion case, our free-streaming bounds include the escaping $Z'$ contribution.

\begin{figure}[!t]
    \centering
    \includegraphics[width=\linewidth]{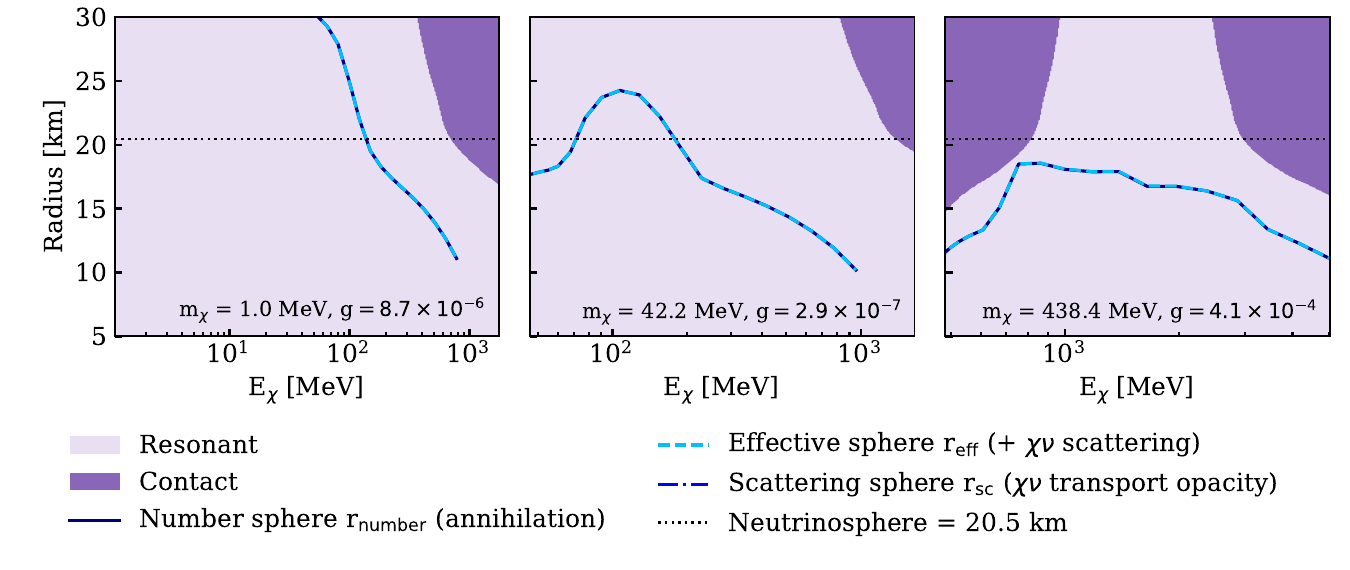}
    \caption{Same as \cref{fig:spheres_case1} for the fixed mass ratio $m_{Z'}=3\,m_\chi$ and three benchmark masses. }
    \label{fig:spheres_case2}
\end{figure}

At low masses, our lower exclusion bounds are weaker than those of Ref.~\cite{Cappiello:2025tws}. This is due to the relative velocity used in their emissivity, $v_{\rm rel}=\sqrt{2(1-\cos\theta)}$ instead of the M{\o}ller factor $1-\cos{\theta}$, which for resonant production overestimates the emissivity by a factor that grows as $T/m_{Z'}$ for light mediators and becomes of order one at $m_\chi\sim200$~MeV. 

For $m_\chi\lesssim40$~MeV, the trapping bounds are set by deep emission, as for light mediators in the previous light dark fermion case. For the energetic dark fermions that escape, the partner energy needed to reach the resonance, $E_{\bar\chi}\geq m_{Z'}^2/4E_\chi$, lies within the bulk of the thermal distribution of the hottest layers. The annihilation opacity then decreases with energy, so that only a narrow window of energetic dark fermions escapes from the hottest layers. 

\begin{figure}[!t]
    \centering
    \includegraphics[width=\linewidth]{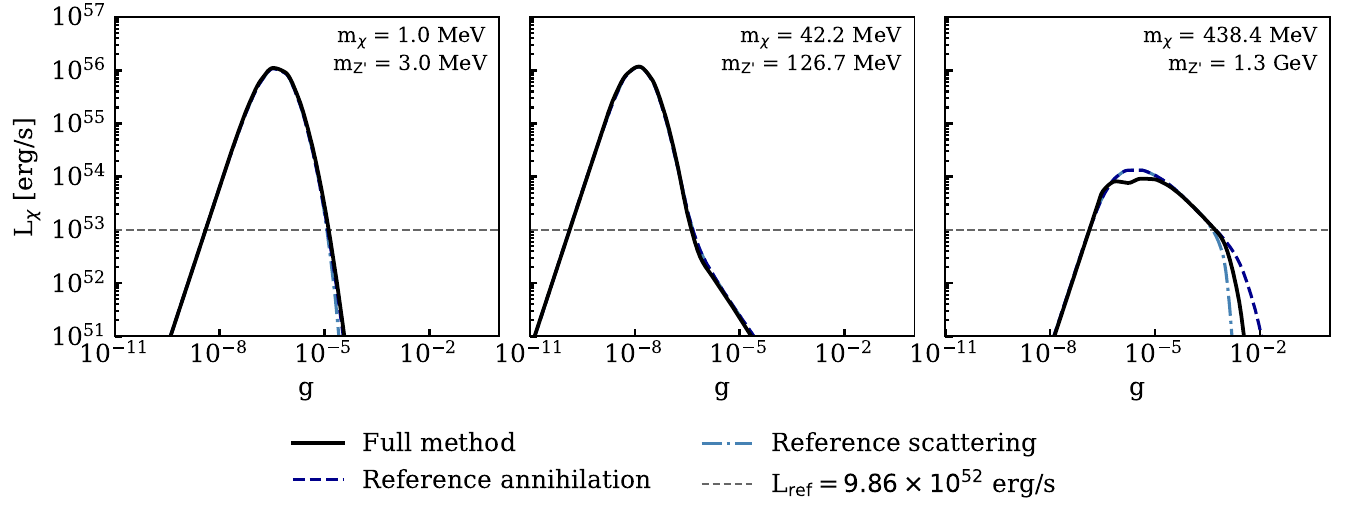}
    \caption{Dark fermion luminosity $L_\chi$ as a function of coupling $g$ for three benchmark dark fermion masses of the fixed mass ratio: $m_{\chi}=$ 1.0, 42.2 and 438.4 MeV. Full method (solid black), reference annihilation (dashed dark blue) and reference scattering (dash-dotted light blue) luminosity curves are compared against the reference neutrino luminosity (horizontal dashed grey).}
    \label{fig:luminosity_vs_coupling_case2}
\end{figure}

For $m_\chi=1$~MeV, the decoupling radius decreases with energy (left panel of \cref{fig:spheres_case2}), as expected for deep emission. At low energies, the effective sphere lies outside the neutrinosphere: these dark fermions are still trapped there, and a fraction of those produced outside flows back inwards, which reduces the luminosity through the second term of Eq.~\eqref{eq:fout_minus_fin}. Our full numerical method automatically accounts for it. In the left panel of \cref{fig:luminosity_vs_coupling_case2}, the full and reference modes agree at the trapping bound, so a thermal source for $\chibar$ is adequate, as in the deep-emission regime of the light dark fermion case.

Around $m_\chi\sim40$~MeV, the trapping bounds in \cref{fig:cooling_bounds_hot_case2} change shape from decreasing to increasing with mass. The partner energy needed to reach the resonance, which grows as $m_\chi^2$ for $m_{Z'}=3m_\chi$, enters the Boltzmann tail. At a given shell, the annihilation opacity then increases with energy, peaks, and decreases as $1/E_\chi^2$ above it as described in \cref{sec:pair_annihilation}. The dark fermions below the peak leave from energy-dependent decoupling surfaces, while those above it are still emitted deep. For $m_\chi=42.2$~MeV (middle panel of \cref{fig:spheres_case2}), the decoupling radius increases with energy at low energies (surface emission) and decreases at high energies (deep emission), so that the trapping bound lies at the transition between both. In the middle panel of \cref{fig:luminosity_vs_coupling_case2}, the reference annihilation mode overestimates the cooling bound by almost $20\%$ if we take a thermal source ($F=F_{\rm prod}=1$) for $m_\chi=42.2$~MeV, since the dark fermions that escape from the surfaces decouple farther out than their partners.

For heavier dark fermions, our trapping bound in \cref{fig:cooling_bounds_hot_case2} grows with $m_\chi$. In this mass regime, the opacity maximum lies far above the thermal energies, so all the energies that carry the luminosity need partners in the Boltzmann tail. Annihilation remains resonant and dominant, but Boltzmann-suppressed at every energy, and the emission is entirely energy-resolved surface emission, with no deep component left. For $m_\chi=438.4$~MeV, dark fermions decouple between $\sim12$ and 18~km (right panel of \cref{fig:spheres_case2}), inside the neutrinosphere for all energies, and the decoupling starts to become less steep with energy. In the right panel of \cref{fig:luminosity_vs_coupling_case2}, both the correction to the thermal source and the contribution of out-scattering and in-scattering lower the cooling bound by almost $12\%$ in combination.

\subsection{Heavy mediator, $m_{Z'}=10$~GeV}

\begin{figure}
    \centering
     \includegraphics[width=0.8\linewidth]{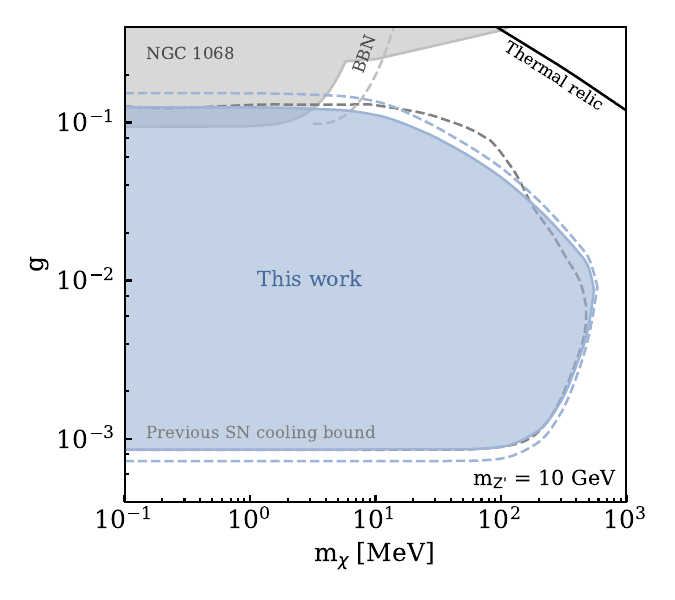}
    \caption{Cooling bounds for the heavy mediator, $m_{Z'}=10$~GeV. The solid  blue region is the cooling bound using $L_\mathrm{ref}=9.86\times10^{52}$ erg/s as the neutrino luminosity reference. The dashed blue line uses $L_\mathrm{ref}=5 \times10^{52}$ erg/s in order to directly compare with the reference used in previous bounds in the literature (dashed gray line) \cite{Cappiello:2025tws}.  We also show constraints from NGC 1068 \cite{Cline:2023tkp} and BBN \cite{Cappiello:2025tws}. The black line shows the couplings that reproduce the thermal relic abundance~\cite{Cappiello:2025tws}.}
    \label{fig:cooling_bounds_hot_case3_compare}
\end{figure}

Lastly, we address the case of a heavy mediator. The cooling bounds for $m_{Z'}=10$~GeV are shown in \cref{fig:cooling_bounds_hot_case3_compare}. Our bounds in solid blue use the neutrino luminosity $L_{\rm ref} = 9.86\times10^{52}$~erg/s, as in the previous case. The two dashed lines are computed at the same reference luminosity $L_{\rm ref} = 5\times10^{52}$~erg/s in order to compare our bounds (dashed blue) directly to previous bounds in the literature (dashed gray). The free-streaming bound of Ref.~\cite{Cappiello:2025tws} is weaker than ours because the emissivity used in their work differs from the one derived from their own cross section by a factor $9/20$ due to the relative velocity and the normalization of the cross section. That weakens the lower exclusion bound by $(20/9)^{1/4}$. Evaluating their expression on our profile reproduces their published lower exclusion bound to within a few percent.
The same factors carry over to the trapping bound, together with a further one from the velocity in their scattering rate. In our transport, $\chi\nu$ scattering is the dominant source of attenuation in the trapping regime, but it does not remove the dark fermions: it redirects them, and most of the scattered particles still leave the neutrinosphere. To isolate the role of in-scattering, we use the reference scattering mode, which counts every scattered dark fermion as lost. 

For $m_{Z'}=10$~GeV, the mediator is too heavy to be in thermal equilibrium in the early universe, and the CMB constraint of \cref{fig:cooling_bounds_hot_case2} is absent. $N_{\rm eff}$ only constrains dark fermions of a few MeV at couplings large enough to reach thermal equilibrium with neutrinos through the heavy mediator, as shown by the BBN constraint, which depends on the thermal history of the early universe, whereas the supernova bounds do not. Along the thermal relic line, $N_{\rm eff}$ excludes $m_\chi\lesssim10$~MeV~\cite{Escudero:2018mvt, Kanemura:2025byi}. 

\begin{figure}
    \centering
    \includegraphics[width=\linewidth]{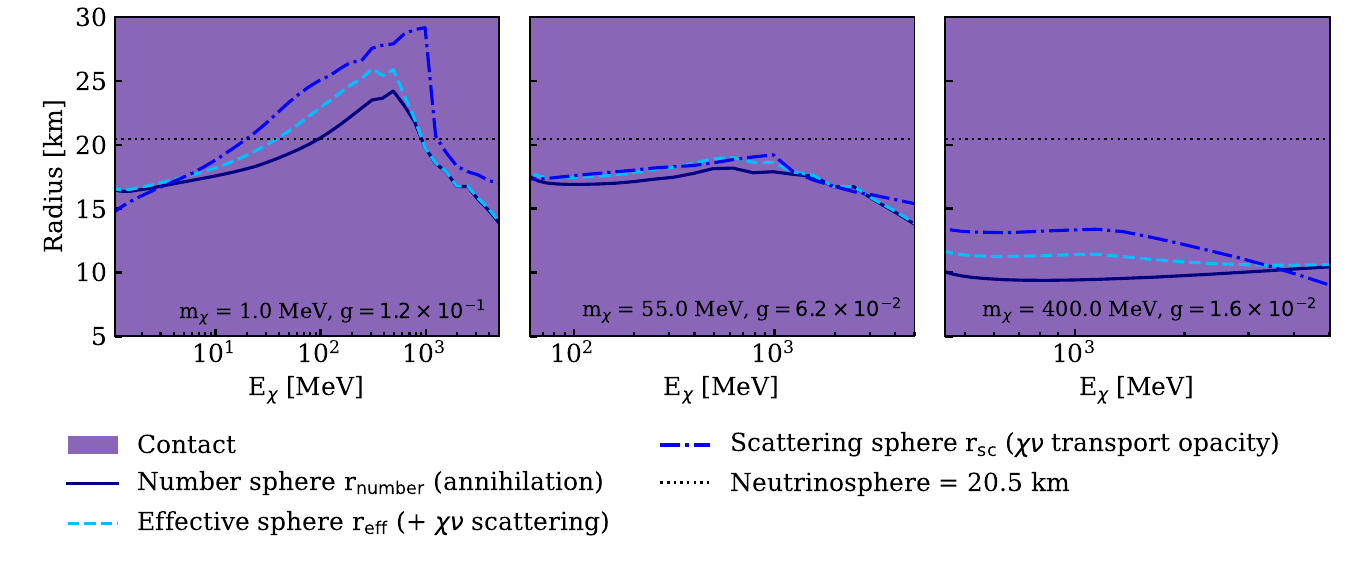}
    \caption{Same as \cref{fig:spheres_case1} for $m_{Z'}=10$~GeV and three benchmark dark fermion masses.}
    \label{fig:spheres_case3}
\end{figure}

Both annihilation and scattering are in the contact limit, and the scattering sphere lies outside the number sphere for all masses (see \cref{fig:spheres_case3}), so scattering is the dominant process. The emission is therefore a dilute blackbody: dark fermions are in local thermal equilibrium inside the number sphere and diffuse out through a scattering atmosphere before streaming freely. The transition from relativistic to non-relativistic dark fermions is smooth, and we discuss its two limits. These limits determine how strongly scattering dilutes the blackbody, and how much a pure-loss treatment lowers the trapping cooling bound.

\begin{figure}[!t]
    \centering
    \includegraphics[width=\linewidth]{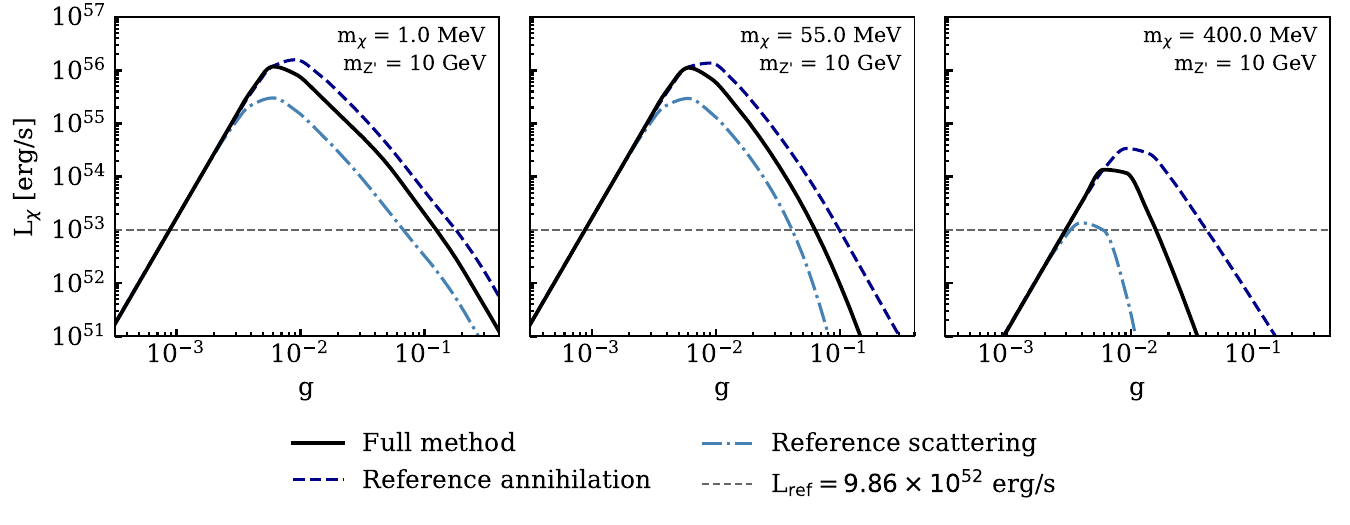}
    \caption{Dark fermion luminosity $L_\chi$ as a function of coupling $g$ for three benchmark dark fermion masses of the heavy mediator case: $m_{\chi}=$~1.0, 55.0 and 400.0 MeV. Full method (solid black), reference annihilation (dashed dark blue) and reference scattering (dash-dotted light blue) luminosity curves are compared against the reference neutrino luminosity (horizontal dashed grey).}
    \label{fig:luminosity_vs_coupling_case3}
\end{figure}
In the relativistic limit, $m_\chi\ll T$, both contact annihilation and scattering scale as $g^4/m_{Z'}^4$, and the densities of the annihilation partners and of the neutrinos that dark fermions scatter on are both of order $T^3$. Scattering then dominates over annihilation only by a roughly constant factor, so that both the full and the pure-loss treatments shift the trapping bound by a roughly mass-independent factor with respect to a bound with contact annihilation only. For $m_\chi=1$~MeV (left panel of \cref{fig:spheres_case3}), the dark fermions are relativistic, and the scattering sphere varies with energy between $\sim15$ and 30~km, whereas the number sphere depends much more weakly on energy. In the left panel of \cref{fig:luminosity_vs_coupling_case3}, the partner correction raises the trapping bound by $2.4\%$, while the net effect of scattering lowers it by $32.4\%$.

In the non-relativistic limit, $m_\chi\gg T$, the annihilation opacity is proportional to the density of partners $\bar\chi$, which is Boltzmann-suppressed as $e^{-m_\chi/T}$, whereas the scattering opacity is set by the neutrino density and is not. Scattering then completely dominates the trapping, increasingly with $m_\chi$. Non-relativistic $\chi$ are also slow and scatter many times before escaping, so counting each scattering as a loss suppresses their luminosity increasingly with mass. Including in-scattering, our upper coupling falls more slowly with $m_\chi$, and the excluded region extends to higher masses. The trapping treatment of Ref.~\cite{Cappiello:2025tws} counts a dark fermion that scatters once as lost, and their upper coupling follows the mass dependence of our pure-loss calculation, falling more steeply and closing the excluded region at a lower mass. The difference between the two trapping bounds therefore comes mainly from the in-scattering included in our transport.

For $m_\chi=55$~MeV (middle panel of \cref{fig:spheres_case3}), the dark fermions are non-relativistic, and the decoupling radius becomes nearly independent of energy as the mass increases ($m_\chi=400$~MeV, right panel), as expected for a dark sphere. For $m_\chi=400$~MeV, dark fermions decouple deep inside the neutrinosphere, at $\sim10$–13~km. In the middle panel of \cref{fig:luminosity_vs_coupling_case3}, for $m_\chi=55$ MeV, both the partner correction and scattering induce more trapping and the cooling bound is lower by $\sim 38\%$. At $m_\chi=400$ MeV (right panel), the net effect of scattering lowers the trapping bound by a factor of $\sim 2.6$, and the reference scattering curve barely reaches $L_{\rm ref}$, so that treating scattering as a pure loss would almost remove the excluded region.

For all three masses in \cref{fig:luminosity_vs_coupling_case3}, the full luminosity curve lies between the reference annihilation and scattering curves, which indicates that the partners could be out of local thermal equilibrium ($F, F_{\rm prod}\neq1$) or that in-scattering is significant. We tested the effects separately and found that the main contribution is from isotropic in-scattering. As expected, considering scattering as a complete loss as in the reference scattering mode underestimates the luminosity. The breakdown of the effects is in \cref{fig:summary_plot_effects_case3} of Appendix~\ref{app:effects}.

\section{Conclusions}
\label{sec:conclusions}

In this work, we have developed a general formalism to compute supernova cooling bounds on new particles pair-produced from a thermal background, by solving the stationary Boltzmann equation across the transition from free streaming to trapping. It accounts for the non-thermal distribution of the annihilation partner, through energy-dependent correction factors for production and annihilation, and for the angular redistribution by isoenergetic scattering. Our transport method only requires that the background distributions are thermal and isotropic. We have applied it to dark fermions coupled to neutrinos through a $Z'$ vector mediator, for which the trapping regime has, so far, only been treated with dark-sphere or escape-probability methods. In the free-streaming regime, our bounds for dark fermions agree with previous ones once the differences in the model and the emissivity are taken into account. In addition, we include the missing $Z'$ contribution when the mediator decays outside the neutrinosphere.

We find that the trapping bounds are sensitive to the energy dependence of the opacities. When annihilation is resonant, it dominates trapping. For $m_\chi=1$~MeV and light mediators, $m_{Z'}\lesssim50$~MeV, dark fermions are produced in the hottest layers and only a narrow window of high energies escapes, a regime that dark-sphere treatments do not capture. For $m_{Z'} \lesssim 15$~MeV, the trapping bounds are stronger than previous ones by up to an order of magnitude. 
For $50\lesssim m_{Z'}\lesssim150$~MeV, the emission moves to colder, energy-dependent decoupling surfaces, and the bounds are weaker by up to three orders of magnitude. For the fixed mass ratio $m_{Z'}=3m_\chi$, the same regimes appear as a function of the dark fermion mass, with deep emission for $m_\chi\lesssim40$~MeV and energy-resolved surface emission above it. For a heavy mediator, $m_{Z'}=10$~GeV, annihilation is in the contact limit and scattering dominates the trapping, and including in-scattering extends the excluded region to higher dark fermion masses than in previous bounds.

The transport effects matter in different regimes. When the emission is deep, the partners are in local thermal equilibrium at the escaping energies, and the thermal assumption is adequate. When it comes from energy-dependent surfaces, dark fermions decouple farther out than their partners, and assuming a thermal partner shifts the trapping bound by 20--30\%. When scattering dominates, as for heavy mediators, it must be treated as a redistribution and not as a loss: scattering lowers the trapping bound by up to a factor of $\sim2.6$, and treating it as a pure loss can almost remove the excluded region.

More generally, our results show that the treatment needed for a trapping bound is set by how the new particles escape, and not only by how strongly they couple. Dark-sphere and escape-probability methods are adequate where their assumptions hold: a single decoupling surface, local thermal equilibrium, and scattering that is negligible, acts as pure diffusion or as a loss. Where the opacity depends strongly on energy, or where scattering redistributes rather than removes the escaping particles, the bound depends on the full energy- and angle-dependent transport. Since these conditions are not specific to the $Z'$ model, we expect the same classification by emission type to guide the choice of treatment for other particles pair-produced in supernovae, and the cooling bounds derived with simplified treatments in those models to be revisited where they fall in the regimes identified here.

\section*{Code availability}

We make the numerical implementation publicly available through \href{https://github.com/Karen-Macias/Dark-Cooling}{\faGithub \ \texttt{DarkCooling}}. When the emission is deep, the \textit{reference annihilation} mode is sufficient, since the partners are a thermal source and scattering is negligible. To include scattering approximately, we recommend using the scattering transport rate in the \textit{reference scattering} mode. The \textit{reference} modes work for any particle model and thermal background. When the emission comes from energy-dependent surfaces, and annihilation dominates, the \textit{full} mode without scattering iterates the correction factors $F$ and $F_{\rm prod}$ to convergence, which works for any $s$-channel annihilation model. When scattering dominates, the \textit{full} mode with isoenergetic scattering accounts for in-scattering and angular redistribution, and works for models with $t/u$-channel scattering. We plan to expand \texttt{DarkCooling} to work in the \textit{full} mode for a wider range of interactions.

\section*{Acknowledgments}
We thank Hans-Thomas Janka for access to the data of the \hotmodel$\,$ model through the Garching Core-Collapse Supernova Data Archive (\url{https://wwwmpa.mpa-garching.mpg.de/ccsnarchive/}). The authors acknowledge support from the Spanish Agencia Estatal de Investigaci\'on through the grant PID2024-155874NB-C22 (TheDeAs) and CEX2025-001574-S, funded by MICIU/AEI 10.13039/501 \allowbreak 100011033 within the research line Origin and Composition of the Universe: Astroparticles and Cosmology (Astro/Cosmo). KMC acknowledges support from the ``la Caixa'' Foundation through the fellowship LCF/BQ/DI22/11940024, and by the Secretaría de Ciencia, Humanidades, Tecnología e Innovación (SECIHTI) through a fellowship associated to CVU number 963413. During the preparation of this manuscript, the authors used Claude Opus 5.5 (Anthropic) to support the revision of the code and to improve the structure and language of the text. The authors reviewed, validated, and critically assessed all AI-assisted outputs and take full responsibility for the content of the manuscript.

\appendix
\section{Legendre expansion of the scattering term}
\label{app:scattering}

\subsection{Isoenergetic collision term}

To make the scattering collision term manageable, we perform a Legendre 
expansion of the kernel as is usually done in the literature, see, e.g., 
Ref.~\cite{Bruenn1985ApJS...58..771B}. We rewrite the scattering kernel in 
terms of Legendre moments of the cosine of the relative angle 
$\cos\theta_{13}$:
\begin{align}
  \mathcal{K}^{\rm in, out}(p_1,p_3,\cos\theta_{13})=&\sum_{\ell}\frac{2\ell+1}{2}\,\mathcal{K}^{\rm in, out}_\ell(p_1,p_3)\,P_\ell(\cos\theta_{13}),
  \\
  \text{where } \mathcal{K}^{\rm in, out}_\ell(p_1,p_3)=&\int_{-1}^{1}\! d\cos\theta_{13}\; P_\ell(\cos\theta_{13})\,\mathcal{K}^{\rm in, out}(p_1,p_3,\cos\theta_{13}).
  \label{eq:Kmoments}
\end{align}

We write the distribution $\fchi(p_1,\mu_1)$ in 
Eq.~\eqref{eq:scattering_operator} in a complete basis in terms of 
Legendre moments of the radial angle,
\begin{equation}
  \fchi(p_1,\mu_1)=\sum_{\ell}f_\ell(p_1)\,P_\ell(\mu_1),
\end{equation}
with
\begin{equation}
  f_\ell(p_1) = \frac{2\ell+1}{2} \int_{-1}^{+1} d\mu_1 P_\ell(\mu_1)\fchi(p_1,\mu_1).
\end{equation}
The relative angle $\cos\theta_{13}$ and the radial angles $\mu$ are 
related to each other by the spherical law of cosines:
\begin{equation}
  \cos\theta_{13} = \mu_3\,\mu_1 + \sqrt{1-\mu_3^2}\sqrt{1-\mu_1^2}\,\cos(\varphi_3-\varphi_1).
\end{equation}

Using the addition theorem and the orthogonality relation, the scattering 
operator given by Eq.~\eqref{eq:scattering_operator} in terms of Legendre 
moments reads:
\begin{equation}
  \mathcal{C}_\text{scat}(p_3,\mu_3)=\frac{2\pi}{2E_3}\!\int_0^\infty\!\frac{p_1^2\,dp_1}{(2\pi)^3 2E_1}
    \Big\{(1-f_3)\!\sum_\ell \mathcal{K}^{\rm in}_\ell\,f_\ell(p_1)P_\ell(\mu_3)
        -f_3\Big[\mathcal{K}^{\rm out}_0-\!\sum_\ell \mathcal{K}^{\rm out}_\ell f_\ell(p_1)P_\ell(\mu_3)\Big]\Big\}.
  \label{eq:scattering_legendre}
\end{equation}
This is the most general scattering collision operator in terms of 
Legendre moments for isotropic backgrounds (in this case, the neutrinos).

We can reduce the collision operator to the isoenergetic approximation. 
The isoenergetic condition over the scattering kernel of 
Eq.~\eqref{eq:Kmoments} is
\begin{align}
    \mathcal{K}^{\rm in}_\ell(p_3,p_1)=\mathcal{K}^{\rm out}_\ell(p_3,p_1)
    &=\mathcal{K}_\ell(p_3)\,\delta(E_1-E_3)\,,
    \label{eq:isoenergetic_kernel}\\
    \mathcal{K}_\ell(p_3) &= \int_0^\infty dE_1\, \mathcal{K}^{\rm in, out}_\ell(p_3,p_1)\,.
\end{align}
Inserting Eq.~\eqref{eq:isoenergetic_kernel} into 
Eq.~\eqref{eq:scattering_legendre}, the isoenergetic scattering collision 
term can be written as~\cite{Bruenn1985ApJS...58..771B, 
Shibata2011PThPh.125.1255S, Rampp:2002bq}
\begin{equation}
  \mathcal{C}_\text{scat}^\text{iso}(E_3,\mu_3)=\frac{p_3}{16\pi^2 E_3}
    \Big\{\sum_\ell \mathcal{K}_\ell(E_3)\,f_\ell(E_3)\,P_\ell(\mu_3)-\mathcal{K}_0(E_3)\,\fchi(E_3,\mu_3)\Big\},
  \label{eq:collapsed}
\end{equation}
where the Pauli blocking of $\chi$ cancels exactly. Grouping constants, 
we define
\begin{equation}
    \phi_\ell(E_3) = \frac{p_3}{16\pi^2 E_3}\mathcal{K}_\ell(E_3)\,,
    \label{eq:phi_ell}
\end{equation}
which leads to Eq.~\eqref{eq:collapsed_main} of the main text.

\subsection{Truncation of the kernel and the Delta--M method}

Although the distribution function $\fchi$ itself can have any angular 
distribution since we do not approximate it, the $\ell=1$ Legendre 
expansion of the scattering kernel is accurate only for mildly 
anisotropic collisions. The series converges as 
$\phi_\ell/\phi_0 \sim \langle\cos\theta\rangle^{\,\ell}$, so truncating 
the scattering collision term at $\ell=1$, 
$\phi_1/\phi_0=\langle\cos\theta\rangle$, introduces both a threshold and 
an error as the scattering becomes more forward-peaked. We obtain the 
angular threshold by requiring the scattering source to be positive. As 
the name suggests, the source is what injects particles into the system 
and is therefore defined as positive. We can rewrite 
Eq.~\eqref{eq:scattering_term} as 
$\mathcal{C}_\text{scat} = S_\text{scat} - \eta_\text{scat}$, where 
$S_\text{scat}$ is the source and  $\eta_\text{scat}$ is the sink. 
Furthermore, we can separate the source into its isotropic and 
anisotropic components: $S_\text{scat} = S_\text{iso} + \mu S_\text{aniso}$, 
where $S_\text{iso} = \phiz J$ and $S_\text{aniso} = 3\phione H$.

Requiring the source to be positive means that 
$|S_{\rm aniso}|\le S_{\rm iso}$, i.e., 
$\frac{|H|}{J}\le \frac{1}{3\langle\cos\theta\rangle}$. Therefore, the 
threshold for the scattering angle is $\langle\cos\theta\rangle<1/3$. 
The value of $1/3$ is not a coincidence: it is the value of the Eddington 
factor $\fEdd = K/J$, with $K$ and $J$ given by Eq.~\eqref{eq:moments}, 
for an isotropic distribution, 
$\fEdd=\int_{-1}^{1}\mu^2\,d\mu\,/\int_{-1}^{1}d\mu = 1/3$, which is 
the closure in the deep trapping or diffusion limit. This confirms that 
the $\ell=1$ truncation of the scattering kernel is able to model the 
relaxation to isotropy of mildly anisotropic scattering. To correctly 
model a perfectly forward-peaked scattering, we would need an infinite 
number of Legendre moments. Therefore, we adopt another approach: the 
Delta--M method, which inverts this scaling~\cite{Wiscombe:1977JAtS}. 
The Delta--M method consists of treating a fraction $\rho$ of the forward 
peak as an unscattered delta function, 
$\rho=\max\!\big(0,(\langle\cos\theta\rangle-\langle\cos\theta\rangle_\ast)/(1-\langle\cos\theta\rangle_\ast)\big)$. 
We choose this fraction as the smallest value that makes the source 
positive, as opposed to the more formal choice 
$\rho=\phi_2/\phiz$ of Ref.~\cite{Wiscombe:1977JAtS}, which requires the 
calculation of the $\ell=2$ moment of the scattering rate. The 
transformations are
\begin{align}
  \phi_0'&=\phi_0(1-\rho),\\
  \phi_1'&=\phi_1-\rho\phi_0,\\
  \langle\cos\theta\rangle'&=\frac{\langle\cos\theta\rangle-\rho}{1-\rho}\le \langle\cos\theta\rangle_\ast,
  \label{eq:deltam}
\end{align}
with $\langle\cos\theta\rangle_\ast=1/3$. The transport rate is 
invariant under these transformations, and the Delta--M rescaling is 
exact in the forward-peak limit $\langle\cos\theta\rangle\to1$, precisely where the original $\ell=1$ truncation fails. In a nutshell, the 
Delta--M scaling discards the $\delta(1-\cos\theta)$ component of the 
kernel, so that a scattering with $\cos\theta=1$ leaves the particle's 
direction unchanged, correctly encoding that a perfectly forward-peaked 
scattering does not produce any angular redistribution.

\section{Reduction of the collision rates}
\label{app:kinematics}

In this appendix we outline the reduction of the 9-dimensional phase-space 
integrals for the production, annihilation and scattering rates to the 
4-dimensional forms of Eqs.~\eqref{eq:Gprod_red} and~\eqref{eq:Gin_red}. 
The reduction is exact under the single assumption that all background 
distributions are isotropic, i.e., functions of energy only.

\subsection{Production and annihilation}
The production and annihilation rates in Eq.~\eqref{eq:boltzmann_full} are, respectively,
    \begin{align}
    \Gprod(E_3)&=\frac{1}{2E_3}\int \dPi_{1}\dPi_{2}\dPi_{4}\,(2\pi)^4\delta^{(4)}(p_1{+}p_2{-}p_3{-}p_4)\,\Msq\;f_1 f_2 (1-f_4),
    \label{eq:Gprod0}\\
    \Gamma_{\rm ann}(E_3)&=\frac{1}{2E_3}\int \dPi_{1}\dPi_{2}\dPi_{4}\,(2\pi)^4\delta^{(4)}(p_1{+}p_2{-}p_3{-}p_4)\,\Msq\;f_4 (1-f_1)(1-f_2).
    \label{eq:kann0}
\end{align}
These are 9-dimensional integrals, but four degrees of freedom are fixed by four-momentum conservation. If the background is isotropic, an extra degree of freedom is fixed. 
We start from Eq.~\eqref{eq:Gprod0} and promote particle 1 to a four-dimensional 
integral with an on-shell delta function, 
$d\Pi_1 = d^4p_1\,(2\pi)\,\delta(p_1^2)\,\theta(p_1^0)/(2\pi)^4$. 
Integrating against the four-momentum delta sets 
$p_1 = P - p_2$, with $P\equiv p_3+p_4$, and leaves the scalar constraint
\begin{equation}
(P-p_2)^2 = s - 2\left(E_P E_2 - \mathbf{P}\cdot\mathbf{p}_2\right) = 0\,,
\label{eq:app_constraint}
\end{equation}
where $E_P = E_3+E_4$ and $s=P^2$. With the polar axis along 
$\mathbf{p}_3$, which is legitimate because the background is isotropic, 
the integrand depends on the azimuths of $\mathbf{p}_2$ and $\mathbf{p}_4$ 
only through their difference $\phi$. One overall azimuthal 
integration therefore gives a factor $2\pi$, and the scalar constraint 
\eqref{eq:app_constraint} is used to eliminate $\phi$. The two 
roots $\pm\phi^\star$ contribute equally, yielding the Jacobian
\begin{equation}
\int d\phi\,\delta\!\left[(P-p_2)^2\right] 
= \frac{1}{E_2\sqrt{a z^2 + b z + c}}\,,
\end{equation}
where $z$ is the cosine of the angle between $\mathbf{p}_2$ and $\mathbf{p}_3$, 
and, with $|\mathbf{P}|^2 = p_3^2+p_4^2+2p_3p_4c_4$,
\begin{equation}
a=-|\mathbf{P}|^2,\qquad
b=2R\,(p_3+p_4c_4),\qquad
c=p_4^2(1-c_4^2)-R^2,\qquad
R\equiv E_3+E_4-\frac{s}{2E_2}\,.
\end{equation}
The factor $1/E_2$ cancels against the neutrino phase-space measure, 
leading to Eq.~\eqref{eq:Gprod_red}. Since $a<0$, the argument of the 
square root is a downward parabola in $z$, and the integration range 
$[z_-,z_+]$ is the interval between its roots intersected with $[-1,1]$.

\subsection{Elastic scattering}

For $\chi(p_1)+\nu(p_2)\to\chi(p_3)+\nu(p_4)$, the four-momentum delta is 
used instead to eliminate the outgoing neutrino, $p_4 = p_2 + q$, with 
momentum transfer $q\equiv p_1-p_3$. The surviving outer cosine is then 
the $\chi$ scattering angle $c_1=\cos\theta_{13}$, which fixes $t=q^2$. 
Proceeding as above, the scalar constraint is spent on the relative 
azimuth between $\mathbf{p}_2$ and $\mathbf{p}_1$, and the coefficients 
of Eq.~\eqref{eq:Gin_red} are, with $|\mathbf{q}|^2=p_1^2+p_3^2-2p_1p_3c_1$,
\begin{equation}
a'=-|\mathbf{q}|^2,\qquad
b'=2R'\,(p_1c_1-p_3),\qquad
c'=p_1^2(1-c_1^2)-R'^2,\qquad
R'\equiv E_1-E_3+\frac{t}{2E_2}\,.
\end{equation}
Note that the roles of the Mandelstam invariants are interchanged with 
respect to production: there, the resonant invariant $s$ is fixed by the 
outer variables $(E_4,c_4)$, while here the propagator invariant $t$ is 
fixed by the outer variables $(E_1,c_1)$.

\section{Impact of individual transport effects on the trapping bound}
\label{app:effects}
\begin{figure}[!t]
    \centering
    \includegraphics[width=\linewidth]{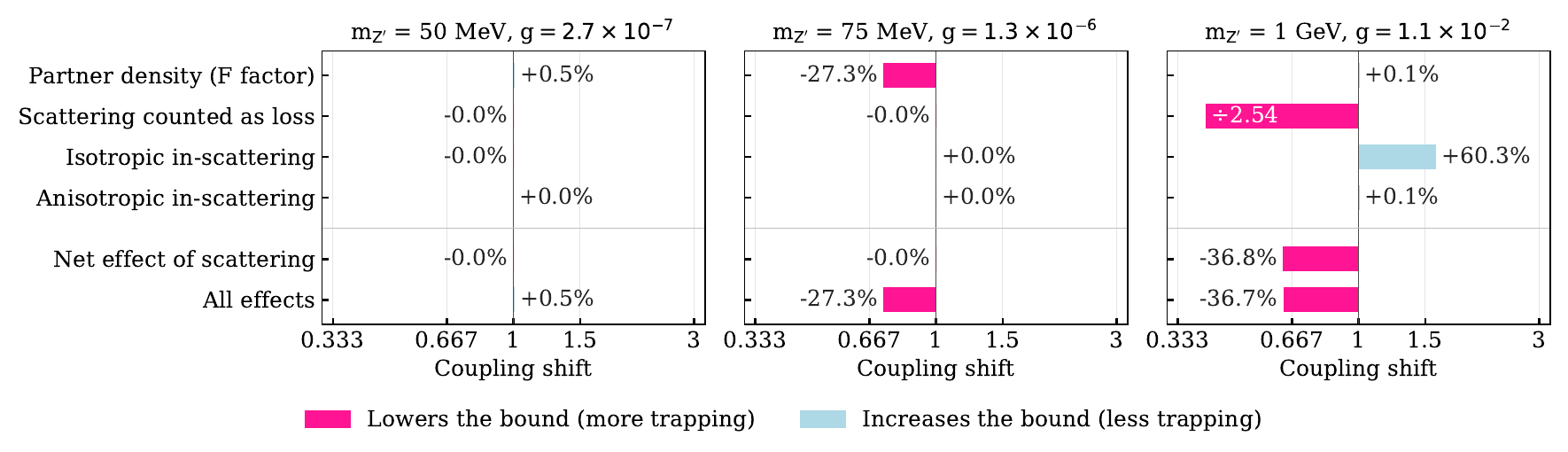}
    \caption{Shift of the trapping bound due to each transport effect for the benchmark masses of the light dark fermion case, $m_\chi=1$~MeV.}
    \label{fig:summary_plot_effects_case1}
\end{figure}
\begin{figure}[!t]
    \centering
    \includegraphics[width=\linewidth]{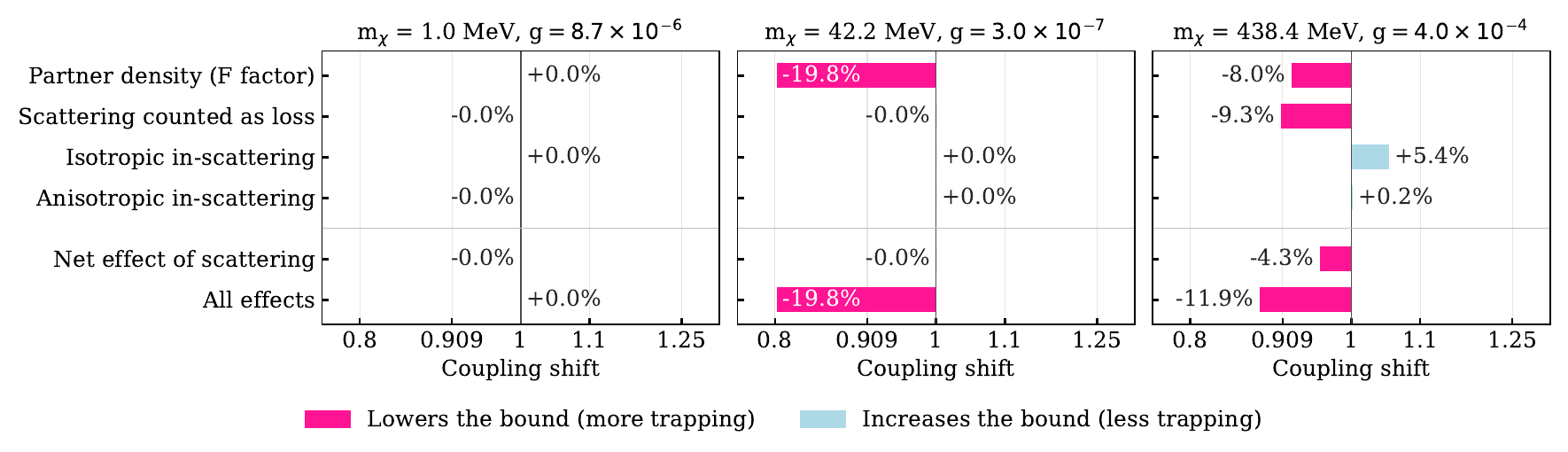}
    \caption{Shift of the trapping bound due to each transport effect for the benchmark masses of the fixed mass ratio $m_{Z'}=3m_\chi$ case.}
    \label{fig:summary_plot_effects_case2}
\end{figure}

\begin{figure}[!t]
    \centering
    \includegraphics[width=\linewidth]{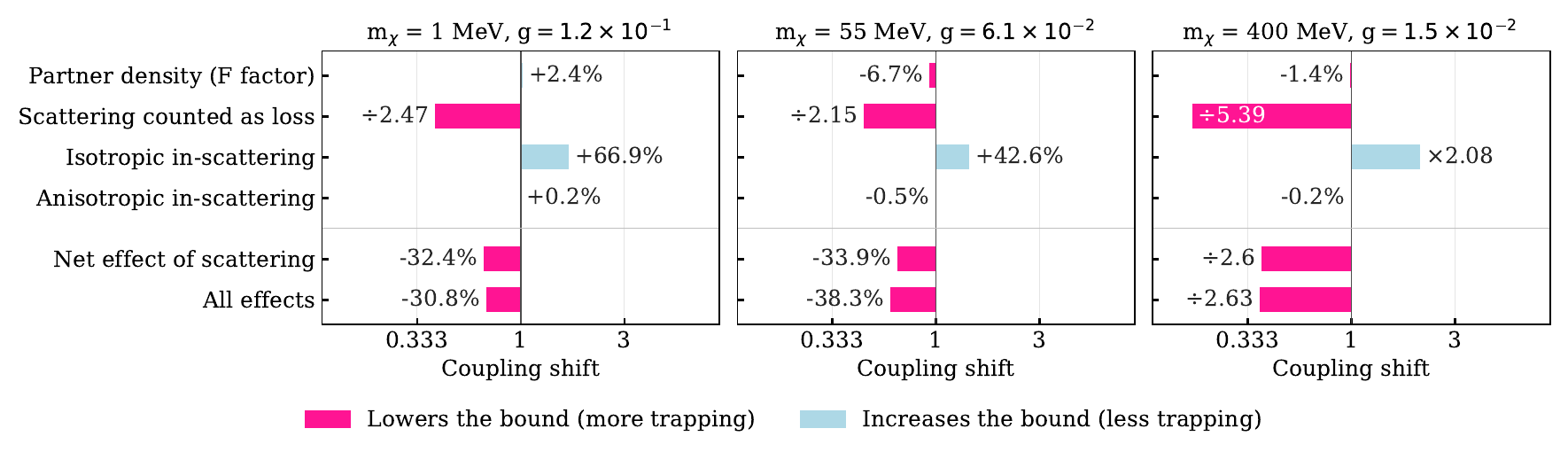}
    \caption{Shift of the trapping bound due to each transport effect for the benchmark masses of the heavy mediator, $m_{Z'}=10$~GeV.}
    \label{fig:summary_plot_effects_case3}
\end{figure}

In this appendix, we quantify the contribution of each ingredient of the full method to the trapping cooling bound. Starting from the reference calculation, we switch on the terms of the collision operator, Eq.~\eqref{eq:boltzmann_full}, one at a time, cumulatively, and record the resulting shift of the coupling at which the luminosity crosses the reference value. The effects considered are: 
\begin{itemize}
    \item \textit{Partner density}. The correction of the pair rates by the partner density, i.e., the factors $F$ in $\Gamma^*_{\rm ann}$ and $F_{\rm prod}$ in $\Gprod^*$.
    \item \textit{Scattering counted as loss}. The removal of dark fermions from a given direction by scattering, $-\phiz\fchi$.
    \item \textit{Isotropic in-scattering}. The isotropic re-injection of scattered dark fermions, $\phiz J$.
    \item \textit{Anisotropic in-scattering}. The first anisotropic correction, $3\phione H\mu$.
\end{itemize}

We also show the net effect of scattering, combining the last three, and the total shift on the trapping cooling bound when all effects are included. The results are shown in Figs.~\ref{fig:summary_plot_effects_case1}--\ref{fig:summary_plot_effects_case3} for the three benchmark cases of Sec.~\ref{sec:results}. Pink bars correspond to effects that lower the trapping bound, i.e., that increase trapping, and blue bars to effects that raise the trapping bound. For the partner density, the results indicate that correcting for a non-thermal $\chibar$ source lowers the trapping bound when the emission comes from energy-resolved surfaces.

When scattering dominates, the general trend is that treating scattering purely as a loss strongly overestimates trapping. Most of this effect is compensated by isotropic in-scattering, so that the net effect of scattering is much smaller than that of the pure-loss treatment. The anisotropic correction is small in all cases considered.

\bibliographystyle{bibi} 
\bibliography{biblio.bib}

\end{document}